\documentclass[journal]{IEEEtran}

\usepackage{amsmath,amssymb,amsfonts}
\usepackage{textcomp}
\usepackage{graphicx}
\usepackage{booktabs}
\usepackage{multirow}
\usepackage{algorithm}
\usepackage{algpseudocode}
\usepackage{cite}
\usepackage{flushend}
\usepackage{placeins}
\usepackage{xcolor}
\usepackage[hidelinks]{hyperref}

\begin{document}

\title{DiffCoSAR: Forward-Consistent Multi-Bounce Discrete Adjoints for Wideband Coherent SAR Electromagnetic Parameter Inversion}

\author{Shuo~Wang,
        Dayong~Tian,
        and~Xiaoyang~Li%
\thanks{\textit{(Corresponding author: Dayong Tian.)}}%
\thanks{Shuo Wang, Dayong Tian, and Xiaoyang Li are with the School of Electronics and Information, Northwestern Polytechnical University, Xi'an 710129, China (e-mail: wshuo@mail.nwpu.edu.cn; dayong.tian@nwpu.edu.cn; lixiaoyang@nwpu.edu.cn).}}

\markboth{IEEE TRANSACTIONS ON AEROSPACE AND ELECTRONIC SYSTEMS}%
{Wang \MakeLowercase{\textit{et al.}}: DiffCoSAR: Forward-Consistent Multi-Bounce Discrete Adjoints for Coherent SAR}

\maketitle

\begin{abstract}
Recovering spatially varying electromagnetic (EM) material parameters of complex 3-D targets directly from coherent synthetic aperture radar (SAR) imagery supports radar target characterization, signature prediction, and material-aware scene modeling. However, existing differentiable EM solvers typically stop at scattered fields or near-field channels, whereas differentiable SAR renderers rely on intensity approximations or neural surrogates instead of differentiating the full wideband coherent imaging chain. We present \textit{DiffCoSAR}, a self-contained differentiable shooting-and-bouncing-ray physical optics (SBR--PO) framework that couples 1- and 2-bounce layered scattering, wideband optical-path echo synthesis, range compression, and time-domain backprojection with exact, forward-consistent discrete adjoints and material Jacobian--vector products. Using shared quadrature moments on a GPU-resident path tape, a 3-frequency broadband dispersion expansion, and a matrix-free Robust Truncated Gauss--Newton (RS-TGN) solver, DiffCoSAR achieves double-precision adjoint consistency ($\le 4.14\times 10^{-15}$) and a $6.28\times$ runtime speedup. Validation against independent 2-D method-of-moments and 3-D Aden--Kerker Mie full-wave references, three complex armored vehicles, and multi-view cluttered benchmarks yields sub-millimeter coating thickness recovery ($1.22\%$ on a 3-D coated sphere; $2.04\%$ global and $0.09\%$ on thick turret absorbers), $51.48/49.85$\,dB withheld HH/VV PSNR, and quantifies X-band identifiability, pose-accuracy, and measured-SAR operating boundaries.
\end{abstract}

\begin{IEEEkeywords}
Backprojection, coherent ray tracing, differentiable SAR, discrete adjoint, electromagnetic parameter inversion, shooting and bouncing rays (SBR).
\end{IEEEkeywords}

\section{Introduction}\label{sec:intro}
\IEEEPARstart{E}{stimating} the electromagnetic (EM) material properties of complex 3-D targets (such as complex permittivity, dielectric or magnetic loss, and radar-absorbing coating thickness) from synthetic aperture radar (SAR) imagery is an important problem in radar target characterization and microwave remote sensing~\cite{jakowatz1996spotlight,ling1989sbr}. Because target materials alter both the amplitude and phase of single- and multi-bounce returns, physically accurate material estimates enable reliable cross-aspect and orthogonal co-polarization (HH-to-VV) signature prediction, synthetic data calibration, and quantitative target analysis~\cite{bhalla1995fast,ulander2003ffbp,xu2006imaging,auer2010raysar}.

Classical SAR dielectric inversion methods rely on pixel-level polarimetric scattering models, such as co-polarized HH/VV Bragg or Fresnel ratios, which work well for distributed rough surfaces~\cite{hajnsek2003inversion}. On complex 3-D man-made targets, however, this pixelwise assumption breaks down for two physical reasons: (i)~layover coherently superposes multiple facets with distinct local incidence angles inside the same range--azimuth resolution cell, and (ii)~target--ground dihedrals couple soil and target reflections multiplicatively across bounces. Recovering spatially varying material parameters on 3-D targets therefore requires computing accurate gradients through the entire coherent physics-to-image chain, from 3-D multi-bounce scattering through wideband echo synthesis, range compression (RC), and time-domain backprojection (BP).

Building on reverse-mode path differentiation~\cite{vicini2021prb}, recent phase-preserving differentiable EM and radar approaches fall into three categories summarized in Table~\ref{tab:lit_comp}. First, differentiable PO and SBR solvers~\cite{chen2023diffsbr,yang2024dposdf,yang2024aps,tan2025dsbr,liu2025fdsbr,emsculptor2026commeng} differentiate scattered EM fields, radar cross section (RCS), or point clouds without pulsed wideband SAR echo synthesis and focusing. Second, coherent raw-signal inverse models target wireless channel calibration or near-field/FMCW MIMO radar~\cite{hoydis2023sionna,hoydis2024learning,lu2026mmdiff,hofmann2025jmw,saleh2026jmw,armouti2026mmir}. Third, differentiable SAR renderers~\cite{fu2022dsr,wilmanski2024drsar,wei2024drt,wei2025igarss,wei2026tgrs,li2025sargs,barbier2025sar,liu2026jrs} backpropagate through image-domain intensity mappings (e.g.,~\cite{wei2024drt}, Eq.~(33)), neural shaders~\cite{wilmanski2024drsar}, or Gaussian surrogates without a phase-coherent raw-echo $\to$ RC $\to$ BP discrete adjoint chain.

\begin{table*}[!t]
\centering
\caption{Comparison With Recent Coherent Differentiable EM and Radar Methods (2023--2026)}
\label{tab:lit_comp}
\footnotesize
\setlength{\tabcolsep}{1.8pt}
\begin{tabular*}{\textwidth}{@{\extracolsep{\fill}}lllll@{}}
\toprule
Work & Coherent Physics Core & Optimized Parameters & Signal / Imaging Chain & Validation Scope \\
\midrule
Sionna RT / mmDiff~\cite{hoydis2023sionna,hoydis2024learning,lu2026mmdiff} & Coherent RT (SBR+image) & Wireless mat., geom. & Channel impulse resp. & Wireless calibration \\
Diff-SBR / DPO-SDF / Yang~\cite{chen2023diffsbr,yang2024dposdf,yang2024aps} & Diff.\ RT / PO & mmWave / PEC / $\varepsilon_r$ & Point cloud / E-field & Sim.\ + mmWave \\
Tan / Liu / EM Sculptor~\cite{tan2025dsbr,liu2025fdsbr,emsculptor2026commeng} & Differentiable SBR+PO & 3-D PEC geometry & Scattered field / RCS & 3-D inv.\ scattering \\
Hofmann / Saleh / mmIR~\cite{hofmann2025jmw,saleh2026jmw,armouti2026mmir} & Coherent multi-b.\ RT & $\varepsilon_r,\sigma$, rough., mat. & Raw MIMO / THz ADC & Sim.\ + real MIMO \\
Wilmanski \& Tamir (2024)~\cite{wilmanski2024drsar} & Diff.\ SAR renderer & 3-D scene geometry & Image-domain render & Sim.\ SAR 3-D recon. \\
Wei \textit{et al.} (2024--2026)~\cite{wei2024drt,wei2025igarss,wei2026tgrs} & Coherent RT (KA+SPM)\textsuperscript{a} & Surface CSVBSDF\textsuperscript{a} & Intensity map (Eq.~33) & Sim.\ + real SAR \\
SAR-GS / Barbier-Renard~\cite{li2025sargs,barbier2025sar} & 3-D GS / height MLP & Scatterers / height & Image-domain render & SAR 3-D recon. \\
\textbf{DiffCoSAR (Ours)} & \textbf{OptiX 1+2-b.\ SBR--PO} & \textbf{5-D EM ($\varepsilon_r,\mu_r,d$)} & \textbf{Raw $\to$ RC $\to$ FP64 BP} & \textbf{3-D Mie, Multi-V., SAMPLE\textsuperscript{b}} \\
\bottomrule
\multicolumn{5}{@{}p{\textwidth}@{}} {\scriptsize\textsuperscript{a}KA: Kirchhoff approximation; SPM: small perturbation method; CSVBSDF: coherent spatially varying bidirectional scattering distribution function. \textsuperscript{b}Unphased magnitude-domain boundary.}
\end{tabular*}
\end{table*}

\begin{figure*}[!t]
\centering
\includegraphics[width=\textwidth]{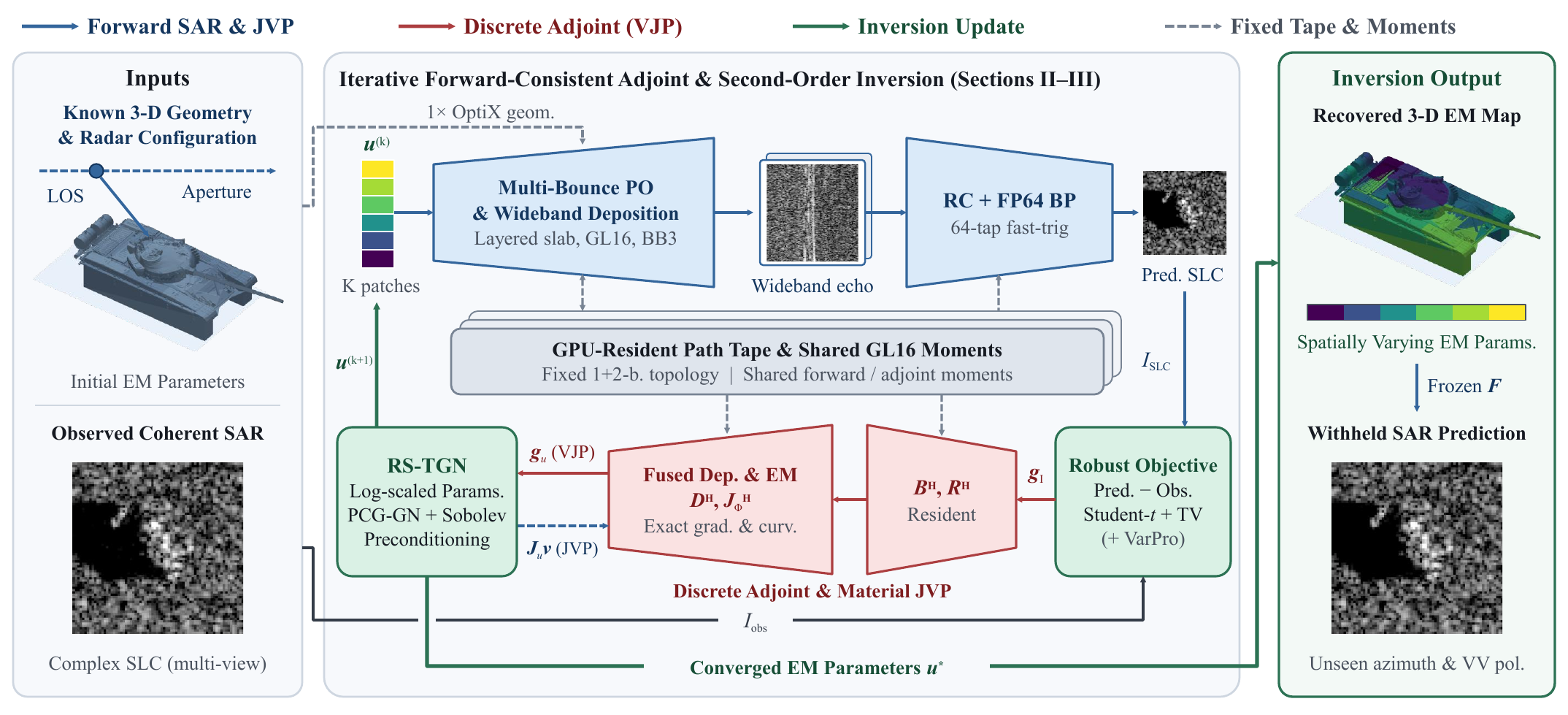}
\caption{Overview of the DiffCoSAR differentiable coherent SAR inversion framework. One-time OptiX ray tracing records a fixed multi-bounce path tape and shared GL16 quadrature moments from known 3-D geometry and radar configuration. Each iteration evaluates the forward coherent SAR operator (blue: multi-bounce layered PO, wideband echo deposition, and RC/FP64 BP focusing), compares predicted and observed complex SLC imagery via a robust objective (green; SAR chips are displayed in magnitude for visualization while all computations retain full complex phase), backpropagates exact discrete adjoint gradients ($\mathcal{B}^H,\mathcal{R}^H,\mathcal{D}^H,J_\Phi^H$, crimson), and queries forward-mode material JVP curvature products ($J_u\mathbf{v}$) inside the matrix-free RS-TGN solver. Converged parameters $\mathbf{u}^*$ yield the recovered 3-D spatial EM map and, under frozen forward evaluation $\mathcal{F}$, withheld-azimuth and HH-to-VV polarization-transfer SAR predictions.}
\label{fig:framework}
\end{figure*}

We present \textit{DiffCoSAR} (Fig.~\ref{fig:framework}), a self-contained differentiable coherent SAR framework for fixed 3-D target geometry and sensor trajectories. Instead of re-tracing rays at every optimization step, DiffCoSAR executes one-time hardware-accelerated OptiX path discovery to record a GPU-resident multi-bounce path tape, and then differentiates the exact discrete forward chain from layered 1- and 2-bounce scattering through wideband optical-path deposition, range compression, and double-precision (FP64) backprojection.

The main contributions of this work are summarized as follows:
\begin{enumerate}
    \item \textbf{Unified Differentiable Coherent SAR Physics Model}: We formulate a forward-consistent 1- and 2-bounce layered SBR--PO scattering, wideband optical-path deposition, and coherent focusing model, together with an in-band 3-frequency quadratic dispersion expansion for finite-thickness coatings, that preserves exact phase coherence from 3-D geometry to complex imagery.
    \item \textbf{Forward-Consistent Discrete Adjoints and GPU Acceleration}: We derive exact matching reverse-mode vector--Jacobian products (VJP) and forward-mode material Jacobian--vector products (JVP), and eliminate the primary SAR compute bottlenecks via shared 16-point Gauss--Legendre (GL16) quadrature moments, single-kernel fused 1+2-bounce VJP, and GPU-resident fast-trigonometric FP64 BP.
    \item \textbf{Robust Matrix-Free Inversion and Physical Boundary Characterization}: We pair our exact JVP/VJP operators with a Robust Truncated Gauss--Newton (RS-TGN) solver combining adaptive complex Student-$t$ M-estimation, log-scaled parameterization, and Charbonnier graph total variation (TV), and systematically establish both material recovery accuracy (against independent 2-D MoM, 3-D Mie, and multi-vehicle benchmarks) and quantitative operating boundaries under parameter collinearity, phase/attitude mismatch, and unphased measured SAR imagery.
\end{enumerate}

\section{Forward Coherent SAR Physical Model}\label{sec:forward}
To make EM parameter inversion both physically faithful and computationally tractable, we decouple geometry-only ray tracing from material-dependent coherent synthesis. Under the $e^{+j\omega t}$ time-harmonic convention (wavenumber $k_0 = 2\pi f_0/c_0$), a 3-D scene is partitioned into $K$ object/patch groups with an active $M$-dimensional material parameter subset ($M\le 5$) $\boldsymbol{\theta} = \{\boldsymbol{\theta}_k\}_{k=0}^{K-1} \in \mathbb{R}^{K\times M}$, where $\boldsymbol{\theta}_k = (\varepsilon_{r,k}',\tan\delta_k, d_k, \mu_{r,k}', \mu_{r,k}'')$ specifies relative permittivity, dielectric loss tangent, coating thickness, and complex permeability ($\mu_r = \mu_r' - j\mu_r''$, $\varepsilon_r = \varepsilon_r' - j\varepsilon_r'\tan\delta$).

For a fixed sensor trajectory and 3-D mesh, one-time OptiX ray tracing builds a GPU-resident path tape $\mathcal{T}$ of $N$ valid 1- and 2-bounce sub-triangle records: pulse index $p_i$, bounce order $b_i\in\{1,2\}$, object chain $(o_{i,1},o_{i,2})$, local incidence cosines and normals $(c_{i,1}, c_i, \mathbf{n}_1, \mathbf{n}_i)$, ray directions $(\hat{\mathbf{k}}_{\mathrm{in},1}, \hat{\mathbf{k}}_{\mathrm{in},i}, \hat{\mathbf{k}}_{\mathrm{out},i})$, baseline complex path amplitude $a_i^{(0)}$, first-bounce facet centroid $\mathbf{c}_{i,1}$ (from the parent 1-bounce tape record for $b_i=2$ target bounces), 3-D sub-triangle vertices $\{\mathbf{q}_{i,v}\}_{v=0}^2$, and sorted vertex optical path lengths $\mathbf{L}_i=(L_{i,0},L_{i,1},L_{i,2})$ with area $A_i$. For ground$\to$vehicle 2-bounce paths where first-bounce ground returns are suppressed, the tape analytically reconstructs bounce~1 on the $z=0$ plane ($\mathbf{n}_1=(0,0,1)^\top$, $\hat{\mathbf{k}}_{\mathrm{in},1}=(k_{\mathrm{in},i,x},k_{\mathrm{in},i,y},-k_{\mathrm{in},i,z})^\top$, $c_{i,1}=k_{\mathrm{in},i,z}$) using the Topp soil permittivity model~\cite{topp1980soil} (fixed moisture $m_v=0.06$, or jointly optimized when background echo is absent). Fixed-topology differentiation omits Reynolds occlusion-boundary integrals, physical theory of diffraction (PTD) edge derivatives, and $b\ge 3$ branches.

Given $\mathcal{T}$, the coherent forward map factorizes into three sequential stages:
\begin{equation}
I_{\mathrm{SLC}}(\boldsymbol{\theta}) = \big(\mathcal{B} \circ \mathcal{R} \circ \mathcal{D} \circ \Phi_{\mathrm{phys}}\big)(\boldsymbol{\theta}),
\label{eq:forward_chain}
\end{equation}
with $\Phi_{\mathrm{phys}}:\mathbb{R}^{K\times M}\to\mathbb{C}^N$, $\mathcal{D}:\mathbb{C}^N\to\mathbb{C}^{N_p\times N_{\mathrm{raw}}}$ (combining fine-grid deposition and anti-aliasing decimation~\eqref{eq:deposit}--\eqref{eq:raw_echo}), $\mathcal{R}:\mathbb{C}^{N_p\times N_{\mathrm{raw}}}\to\mathbb{C}^{N_p\times N_{\mathrm{rc}}}$, $\mathcal{B}:\mathbb{C}^{N_p\times N_{\mathrm{rc}}}\to\mathbb{C}^{H\times W}$, and composite focusing operator $\mathcal{I}\triangleq\mathcal{B}\circ\mathcal{R}$.

\subsection{Layered Multi-Bounce Electromagnetic Response}\label{sec:stage1}
To represent both bulk dielectric surfaces and metal-backed radar-absorbing coatings within a unified formulation that is smooth and differentiable within each material branch ($d=0$ half-space vs.\ $d>0$ PEC-backed layer), we parameterize each interaction by its local incidence cosine $c\in(0,1]$ and longitudinal propagation factor $q=\sqrt{\varepsilon_r\mu_r - (1-c^2)}$, choosing the passive branch $\operatorname{Im}(q)\le 0$ ($\operatorname{Re}(q)>0$ if $\operatorname{Im}(q)=0$). With wave impedances $z_0^{\mathrm{TE}}=1/c$, $z_0^{\mathrm{TM}}=c$, $z^{\mathrm{TE}}=\mu_r/q$, $z^{\mathrm{TM}}=q/\varepsilon_r$, and two-way layer phase factor $\zeta = e^{-2jk_0 q d}$, the unified TE/TM reflection coefficient is
\begin{equation}
\Gamma(\boldsymbol{\theta}, c) =
\begin{cases}
\dfrac{z - z_0}{z + z_0}, & d = 0\text{ (half-space)},\\[6pt]
\dfrac{\alpha - \beta}{\alpha + \beta}, & d > 0\text{ (PEC-backed layer)},
\end{cases}
\label{eq:ram_gamma}
\end{equation}
where $\alpha = z(1 - \zeta)$ and $\beta = z_0(1 + \zeta)$ yield $\boldsymbol{\Gamma}=(\Gamma_{\mathrm{TE}},\Gamma_{\mathrm{TM}})$. The $d=0$ branch models an unbounded half-space, whereas $d>0$ models a metal-backed finite-thickness layer converging continuously to bare PEC ($\Gamma_{\mathrm{TE}}=\Gamma_{\mathrm{TM}}=-1$) as $d\to 0^+$. Section~\ref{sec:broadband3} extends~\eqref{eq:ram_gamma} across the full RF band $f\in f_0+[0,B]$ to capture in-band coating dispersion.

To avoid polarization sign ambiguities across multi-bounce reflections, the orthonormal local TE/TM basis for unit outward normal $\mathbf{n}$ and incident direction $\hat{\mathbf{k}}_{\mathrm{in}}$ ($c=-\hat{\mathbf{k}}_{\mathrm{in}}\!\cdot\!\mathbf{n}>0$) is defined as
\begin{equation}
\hat{\mathbf{t}}_s = \frac{\hat{\mathbf{k}}_{\mathrm{in}}\times\mathbf{n}}{\|\hat{\mathbf{k}}_{\mathrm{in}}\times\mathbf{n}\|_2}, \quad
\hat{\mathbf{t}}_p = \hat{\mathbf{k}}_{\mathrm{in}}\times\hat{\mathbf{t}}_s, \quad
\hat{\mathbf{t}}_p^{\mathrm{ref}} = \hat{\mathbf{t}}_p - 2(\hat{\mathbf{t}}_p\!\cdot\!\mathbf{n})\mathbf{n},
\label{eq:tetm_basis}
\end{equation}
falling back to any unit vector $\hat{\mathbf{t}}_s\perp\mathbf{n}$ at normal incidence ($\|\hat{\mathbf{k}}_{\mathrm{in}}\times\mathbf{n}\|_2<10^{-12}$). The mirror-reflection convention $\hat{\mathbf{t}}_p^{\mathrm{ref}}=\hat{\mathbf{t}}_p-2(\hat{\mathbf{t}}_p\!\cdot\!\mathbf{n})\mathbf{n}$ (as opposed to $+\hat{\mathbf{k}}_{\mathrm{ref}}\times\hat{\mathbf{t}}_s$) pairs with $z_0^{\mathrm{TM}}=c, z^{\mathrm{TM}}=q/\varepsilon_r$ in~\eqref{eq:ram_gamma} so that normal-incidence PEC reflection ($\Gamma_{\mathrm{TE}}=\Gamma_{\mathrm{TM}}=-1$) reverses both polarizations without a $180^\circ$ TM sign flip. Let $\hat{\mathbf{e}}_{\mathrm{tx}}(\hat{\mathbf{k}})$ denote the normalized transverse projection of the aperture H- or V-axis perpendicular to $\hat{\mathbf{k}}$. For 1-bounce paths ($b_i=1$), the terminal facet reduces to $o_{i,2}=o_{i,1}$, $\boldsymbol{\Gamma}^{(2)}=\boldsymbol{\Gamma}^{(1)}$, and $\mathbf{E}_{\mathrm{inc}}^{(2)}=\hat{\mathbf{e}}_{\mathrm{tx}}(\hat{\mathbf{k}}_{\mathrm{in},i})$. For 2-bounce paths ($b_i=2$), bounce~1 maps $\hat{\mathbf{e}}_{\mathrm{inc}}=\hat{\mathbf{e}}_{\mathrm{tx}}(\hat{\mathbf{k}}_{\mathrm{in},1})$ to $\mathbf{E}_{\mathrm{inc}}^{(2)}=\mathbf{E}_{\mathrm{ref}}^{(1)}(\boldsymbol{\theta}_{o_{i,1}})=\Gamma_{\mathrm{TE}}^{(1)}(\hat{\mathbf{e}}_{\mathrm{inc}}\!\cdot\!\hat{\mathbf{t}}_s^{(1)})\hat{\mathbf{t}}_s^{(1)} + \Gamma_{\mathrm{TM}}^{(1)}(\hat{\mathbf{e}}_{\mathrm{inc}}\!\cdot\!\hat{\mathbf{t}}_p^{(1)})\hat{\mathbf{t}}_p^{\mathrm{ref}}$.

At the terminal facet of path $i$, with local basis $(\hat{\mathbf{t}}_s,\hat{\mathbf{t}}_p)$ from~\eqref{eq:tetm_basis}, $\hat{\mathbf{s}}_h=\mathbf{n}_i\times\hat{\mathbf{t}}_s$, and $(E_s,E_p)=(\mathbf{E}_{\mathrm{inc}}^{(2)}\!\cdot\!\hat{\mathbf{t}}_s,\mathbf{E}_{\mathrm{inc}}^{(2)}\!\cdot\!\hat{\mathbf{t}}_p)$, the PO surface currents and co-polarized projection along receive axis $\hat{\mathbf{e}}_{\mathrm{rx}}=\hat{\mathbf{e}}_{\mathrm{tx}}(\hat{\mathbf{k}}_{\mathrm{out},i})$ are
\begin{align}
\mathbf{J}_i &= (1-\Gamma_{\mathrm{TE}}^{(2)})E_s c_i\,\hat{\mathbf{t}}_s - (1-\Gamma_{\mathrm{TM}}^{(2)})E_p\,\hat{\mathbf{s}}_h, \label{eq:po_j}\\
\mathbf{M}_i &= -(1+\Gamma_{\mathrm{TM}}^{(2)})E_p c_i\,\hat{\mathbf{t}}_s - (1+\Gamma_{\mathrm{TE}}^{(2)})E_s\,\hat{\mathbf{s}}_h, \label{eq:po_m}\\
\begin{split}
h_i(\boldsymbol{\theta}_{o_{i,1}},\boldsymbol{\theta}_{o_{i,2}}) &= \mathcal{P}_i(\mathbf{E}_{\mathrm{inc}}^{(2)},\boldsymbol{\Gamma}^{(2)}) \\
&= \hat{\mathbf{e}}_{\mathrm{rx}}\!\cdot\!\big[\mathbf{J}_i - (\mathbf{J}_i\!\cdot\!\hat{\mathbf{k}}_{\mathrm{out},i})\hat{\mathbf{k}}_{\mathrm{out},i} - \hat{\mathbf{k}}_{\mathrm{out},i}\!\times\!\mathbf{M}_i\big].
\end{split}
\label{eq:po_op}
\end{align}
Because all geometric spreading, antenna-pattern, visibility $\chi_i$, and Kirchhoff surface roughness factors are independent of $\boldsymbol{\theta}$, we factor them once via the ratio $\gamma_i = a_i^{(0)} / h_i(\boldsymbol{\theta}_{o_{i,1}}^{(0)},\boldsymbol{\theta}_{o_{i,2}}^{(0)})$ (reusing the forward simulator's path-amplitude output interface without duplicating spreading or aperture routines), yielding
\begin{equation}
a_i(\boldsymbol{\theta}) = \gamma_i\, h_i(\boldsymbol{\theta}_{o_{i,1}},\boldsymbol{\theta}_{o_{i,2}}),
\label{eq:amp_calib}
\end{equation}
where $\gamma_i$ absorbs $\exp(-2k_0^2\sum_b\sigma_b^2 c_b^2)$ and all geometry terms. Generating the baseline tape at a lossy mid-box $\boldsymbol{\theta}^{(0)}$ avoids Brewster nulls and enforces $|h_i(\boldsymbol{\theta}^{(0)})|>10^{-30}$ with zero violations ($\min_i |h_i|\ge 1.28\times 10^{-6}$ across all $52.83$M paths). Every mesh facet with area $A>A_{\mathrm{sub}}$ is barycentrically subdivided ($K_f=\lceil\sqrt{A/A_{\mathrm{sub}}}\rceil$); clipped 2-bounce polygons are fan-triangulated into independent tape entries ($A_i>10^{-12}$\,m$^2$), both ground$\to$vehicle and vehicle$\to$ground orders are recorded separately, and the rough $K$-distributed background $s_{\mathrm{bg}}$ is coherently synthesized on a surface grid with OptiX target-shadow visibility.

\subsection{Wideband Echo Synthesis}\label{sec:stage2}
Unlike point-scatterer approximations that collapse each facet to a single range impulse, wideband SAR facets span multiple fine delay cells and exhibit continuous linear phase variation across their surface. For each sub-triangle $i$ with sorted vertex optical path lengths $L_{i,0}\le L_{i,1}\le L_{i,2}$ ($\Delta L_{\mathrm{tri}}=L_{i,2}-L_{i,0}$; degenerate facets $\Delta L_{\mathrm{tri}}\le 10^{-12}$\,m reduce to a cubic-Lagrange impulse $A_i e^{-jk_0 L_{i,0}}$, and zero-width segments $L_{\mathrm{hi}}=L_{\mathrm{lo}}$ are skipped), under a linear in-plane optical-path approximation across the planar sub-triangle its area distribution along optical path $L$ is the exact piecewise-linear triangle density $\rho_i(L)=s_{\mathrm{seg}}(L-L_{\mathrm{ref}})$ with $\int \rho_i(L)\,\mathrm{d}L=A_i$:
\begin{equation}
\rho_i(L) =
\begin{cases}
\dfrac{2A_i(L - L_{i,0})}{(L_{i,1}-L_{i,0})\Delta L_{\mathrm{tri}}}, & L\in[L_{i,0},L_{i,1}],\\[6pt]
\dfrac{2A_i(L_{i,2} - L)}{(L_{i,2}-L_{i,1})\Delta L_{\mathrm{tri}}}, & L\in[L_{i,1},L_{i,2}],
\end{cases}
\label{eq:tri_rho}
\end{equation}
where $(s_{\mathrm{seg}},L_{\mathrm{ref}})=\big(\frac{2A_i}{(L_{i,1}-L_{i,0})\Delta L_{\mathrm{tri}}},\,L_{i,0}\big)$ on $[L_{i,0},L_{i,1}]$ and $\big(\frac{-2A_i}{(L_{i,2}-L_{i,1})\Delta L_{\mathrm{tri}}},\,L_{i,2}\big)$ on $[L_{i,1},L_{i,2}]$. On the oversampled fine delay grid ($f_{s,\mathrm{fine}}=O_s f_s$, $\Delta L=c_0/f_{s,\mathrm{fine}}$, node optical path $L_n = c_0(t_{0,\mathrm{raw}}+n/f_{s,\mathrm{fine}})$), each segment--cell overlap $[L_{\mathrm{lo}},L_{\mathrm{hi}}]$ is mapped to GL16 nodes $L_q=\frac{1}{2}(L_{\mathrm{lo}}+L_{\mathrm{hi}})+\frac{1}{2}(L_{\mathrm{hi}}-L_{\mathrm{lo}})t_q^{\mathrm{GL}}$ ($t_q^{\mathrm{GL}}\in[-1,1]$) and integrated against $e^{-jk_0 L}$ and 4-point cubic Lagrange weights $w_m(u)=\prod_{l\neq m}\frac{u-(l-1)}{m-l}$ over local node offsets $l-1\in\{-1,0,1,2\}$ ($m\in\{0..3\}$):
\begin{equation}
S_{\mathrm{fine}}[p,\nu] = \sum_{i:\,p_i=p} a_i(\boldsymbol{\theta})\, W_{i,\nu}(\mathbf{L}_i, A_i),
\label{eq:deposit}
\end{equation}
with $W_{i,n-1+m} = \sum_{\mathrm{seg}} \frac{L_{\mathrm{hi}}-L_{\mathrm{lo}}}{2}\allowbreak\sum_{q=0}^{15}\omega_q^{\mathrm{GL}}\rho_i(L_q)\allowbreak e^{-jk_0 L_q}w_m((L_q-L_n)/\Delta L)$. Fast-time chirp/anti-aliasing filtering and stride-$O_s$ decimation then form the demodulated raw radar echo:
\begin{equation}
s_{\mathrm{raw}}(\boldsymbol{\theta}) = s_{\mathrm{bg}} + \mathcal{F}_{\mathrm{aa}}\big(S_{\mathrm{fine}}(\mathbf{a}(\boldsymbol{\theta}))\big),
\label{eq:raw_echo}
\end{equation}
where $\mathcal{F}_{\mathrm{aa}}$ multiplies $\operatorname{FFT}(S_{\mathrm{fine}}[p,\cdot])$ by $S_{\mathrm{tx}}(f)H_{\mathrm{aa}}(f)$ for a single-sided baseband LFM chirp $s_{\mathrm{tx}}(t)=\mathrm{rect}((t-T_p/2)/T_p)e^{j\pi(B/T_p)t^2}$ spanning $f\in f_0+[0,B]$ (spectral center $+B/2$) and raised-cosine anti-aliasing window $H_{\mathrm{aa}}(f)$ (flat passband on $[0,B]$ with transition width $\Delta f_{\mathrm{guard}}=\frac{1}{2}(f_s-B)=73.875$\,MHz), applies IFFT, and decimates at stride $O_s$.

\subsection{Coherent SAR Focusing}\label{sec:stage3}
To map wideband raw pulses into a focused complex image without sacrificing phase accuracy on wide-angle apertures, range compression $\mathcal{R}$ applies Taylor-weighted ($-35$\,dB sidelobes, $\bar{n}=4$) matched filtering $H_{\mathrm{rc}}(f)$ to produce $s_{\mathrm{rc}}\in\mathbb{C}^{N_p\times N_{\mathrm{rc}}}$ starting at $t_{0,\mathrm{rc}}=t_{0,\mathrm{raw}}-T_p$. Time-domain BP $\mathcal{B}$ then focuses each pixel $x$ at 3-D coordinate $\mathbf{r}_x$ via $T=64$-tap normalized Hann-windowed sinc interpolation $K_{p,x,t}=\tilde{K}(d_{p,x,t})/\sum_{t'}\tilde{K}(d_{p,x,t'})$ with $\tilde{K}(d)=\mathrm{sinc}(d)\cdot\frac{1}{2}(1+\cos(2\pi d/T))$ and $d_{p,x,t}=\mathrm{frac}_{p,x}-m_t$:
\begin{equation}
I_{\mathrm{SLC}}[x] = \sum_{p=0}^{N_p-1} \Lambda_{p,x} \sum_{t=0}^{T-1} K_{p,x,t}\, e^{-j\psi_{\mathrm{dem}} m_t}\, s_{\mathrm{rc}}[p, \ell_{p,x} + m_t],
\label{eq:bp_fwd}
\end{equation}
where $R_{p,x}=\|\mathbf{r}_{\mathrm{tx}}(p)-\mathbf{r}_x\|_2$, $\ell_{p,x}=\lfloor(2R_{p,x}/c_0 - t_{0,\mathrm{rc}})f_s\rfloor$, $\mathrm{frac}_{p,x}=(2R_{p,x}/c_0 - t_{0,\mathrm{rc}})f_s - \ell_{p,x}$, $m_t=-T/2+1+t$, $\psi_{\mathrm{dem}}=\pi B/f_s$ demodulates the single-sided $+B/2$ baseband carrier to zero frequency before sinc interpolation, and $\Lambda_{p,x}$ absorbs azimuth Taylor weights, spherical spreading, and $e^{+j(2k_0 R_{p,x}+\psi_{\mathrm{dem}}\mathrm{frac}_{p,x})}$.

\section{Differentiable SAR Framework}\label{sec:method}
\subsection{Forward-Consistent Discrete Adjoints}\label{sec:adjoint}
To ensure that optimization gradients match the discrete forward simulation to machine precision and avoid stagnation from continuous-vs.-discrete adjoint mismatch, we differentiate the exact discrete operators~\eqref{eq:raw_echo}--\eqref{eq:bp_fwd}. Adopting the Euclidean Wirtinger convention $g_z = 2\,\partial\mathcal{L}/\partial z^*$ ($\mathrm{d}\mathcal{L}=\operatorname{Re}\langle g_z,\mathrm{d}z\rangle$), reverse-mode differentiation through the affine imaging chain gives
\begin{equation}
\nabla_{\boldsymbol{\theta}} \mathcal{L} = \operatorname{Re}\!\left( J_{\Phi_{\mathrm{phys}}}(\boldsymbol{\theta})^H\, \mathcal{D}^H\, \mathcal{R}^H\, \mathcal{B}^H\, g_{I_{\mathrm{SLC}}} \right),
\label{eq:adjoint_chain}
\end{equation}
where $\mathcal{B}^H$ scatters $g_{\mathrm{rc}}[p, \ell_{p,x}+m_t] \mathrel{+}= K_{p,x,t}\, e^{+j\psi_{\mathrm{dem}} m_t}\, \Lambda_{p,x}^*\, g_{I_{\mathrm{SLC}}}[x]$, $\mathcal{R}^H$ applies conjugate matched filtering, and $\mathcal{D}^H$ first zero-inserts and conjugate-filters via $\mathcal{F}_{\mathrm{aa}}^H$ to obtain $g_{\mathrm{fine}}$ and then contracts $g_{a,i} = \sum_{\nu} W_{i,\nu}^*\, g_{\mathrm{fine}}[p_i, \nu]$.

Because $\mathcal{P}_i(\mathbf{E}_{\mathrm{inc}}^{(2)},\boldsymbol{\Gamma}^{(2)})$ in~\eqref{eq:po_j}--\eqref{eq:po_op} is homogeneous linear in $\mathbf{E}_{\mathrm{inc}}^{(2)}$ but affine in $\boldsymbol{\Gamma}^{(2)}$ (via the constant terms $1$ in $1-\Gamma_{\mathrm{TE}}$ and $-(1+\Gamma_{\mathrm{TM}})$), differentiating~\eqref{eq:po_j}--\eqref{eq:po_op} with respect to $\boldsymbol{\theta}_{o_{i,2}}$ drops those constants and defines the purely linear derivative operator $\mathcal{P}_i^{\mathrm{deriv}}(\mathbf{E},\delta\boldsymbol{\Gamma})$ using $\delta\mathbf{J}_i = -\delta\Gamma_{\mathrm{TE}}E_s c_i\hat{\mathbf{t}}_s + \delta\Gamma_{\mathrm{TM}}E_p\hat{\mathbf{s}}_h$ and $\delta\mathbf{M}_i = -\delta\Gamma_{\mathrm{TM}}E_p c_i\hat{\mathbf{t}}_s - \delta\Gamma_{\mathrm{TE}}E_s\hat{\mathbf{s}}_h$. For each 2-bounce path $(o_{i,1},o_{i,2})$, the coupled partial derivatives are
\begin{align}
\frac{\partial a_i}{\partial \theta_{o_{i,1},j}} &= \gamma_i\, \mathcal{P}_i\!\left(\frac{\partial \mathbf{E}_{\mathrm{ref}}^{(1)}}{\partial \theta_{o_{i,1},j}},\, \boldsymbol{\Gamma}^{(2)}\right), \label{eq:b2_deriv1}\\
\frac{\partial a_i}{\partial \theta_{o_{i,2},j}} &= \gamma_i\, \mathcal{P}_i^{\mathrm{deriv}}\!\left(\mathbf{E}_{\mathrm{ref}}^{(1)},\, \frac{\partial \boldsymbol{\Gamma}^{(2)}}{\partial \theta_{o_{i,2},j}}\right), \label{eq:b2_deriv}
\end{align}
with object-level gradient accumulation
\begin{equation}
\frac{\partial \mathcal{L}}{\partial \theta_{o,j}} = \sum_{i}\!\operatorname{Re}\!\left[g_{a,i}^*\!\left(\delta_{b_i,2}\delta_{o,o_{i,1}}\frac{\partial a_i}{\partial \theta_{o_{i,1},j}} + \delta_{o,o_{i,2}}\frac{\partial a_i}{\partial \theta_{o_{i,2},j}}\right)\right],
\label{eq:mat_accum}
\end{equation}
which handles both cross-object dihedrals and same-object double bounces ($o_{i,1}=o_{i,2}$) without double counting.

\subsection{GPU Acceleration and Shared Quadrature Moments}\label{sec:gl16}
In pulsed wideband SAR, evaluating~\eqref{eq:deposit} and its adjoint naively is bottlenecked by FP64 transcendental throughput and memory traffic: direct GL16 requires $16$ \texttt{sincos} calls per cell ($\sim 1.09\times 10^9$ per pass on $9.92$M paths), and naive adjoints load $g_{\mathrm{fine}}$ $64$ times per cell. Because $\rho_i(L)$ is linear in $L$ across any \textit{full interior cell} ($[L_n,L_n+\Delta L]\subseteq[L_{\mathrm{lo}},L_{\mathrm{hi}}]$), we factor the carrier phase $e^{-jk_0 L_n}$ outside the integral. With $\kappa=k_0\Delta L$ and unit-cell GL16 quadrature $Q_{16}[f]=\sum_{q=0}^{15}\frac{1}{2}\omega_q^{\mathrm{GL}}f((1+t_q^{\mathrm{GL}})/2)$, the exact cell weight rearranges algebraically to
\begin{multline}
W_{i,n-1+m} = \Delta L\, e^{-jk_0 L_n}\\
\times \left[s_{\mathrm{seg}}(L_n - L_{\mathrm{ref}}) C_{m,0}(\kappa) + s_{\mathrm{seg}}\Delta L\, C_{m,1}(\kappa)\right],
\label{eq:moments}
\end{multline}
where $C_{m,0}(\kappa)=Q_{16}[w_m(u)e^{-j\kappa u}]$ and $C_{m,1}(\kappa)=Q_{16}[u\,w_m(u)e^{-j\kappa u}]$ are eight complex constants precomputed once (matching direct GL16 to $3.14\times 10^{-16}$). Equation~\eqref{eq:moments} drives both forward scatter and adjoint gather: consecutive interior cells advance $e^{-jk_0 L_n}$ via a single complex multiply $e^{-j\kappa}$ (resynced every 64 cells) and cut $g_{\mathrm{fine}}$ loads from $64$ to $4$, while the $\le 2$ partial boundary cells per segment use symmetric 16-node GL16. Algorithm~\ref{alg:fused_vjp} fuses this gather with~\eqref{eq:mat_accum} in a single CUDA kernel so $\mathbf{g}_a\in\mathbb{C}^N$ is never written to global memory. Similarly, precomputing $(\ell_{p,x},\mathrm{frac}_{p,x},\Lambda_{p,x})$ and 64-tap tables on GPU with $\sin(\pi(\mathrm{frac}-m))=(-1)^m\sin(\pi\,\mathrm{frac})$ reduces FP64 trig calls in~\eqref{eq:bp_fwd} and $\mathcal{B}^H$ from $256$ to $2$ per thread.

\begin{algorithm}[!t]
\caption{Shared-GL16 Single-Kernel Fused 1+2-Bounce VJP}
\label{alg:fused_vjp}
\footnotesize
\begin{algorithmic}[1]
\Require GPU tape $\mathcal{T}$ ($N$ paths), material table $\boldsymbol{\theta}_{\mathrm{all}}\in\mathbb{R}^{N_{\mathrm{obj}}\times 5}$, adjoint echo $g_{\mathrm{fine}}\in\mathbb{C}^{N_p\times N_{\mathrm{fine}}}$, moments $\{C_{m,0}(\kappa), C_{m,1}(\kappa)\}_{m=0}^3$.
\Ensure Material gradient $\nabla_{\boldsymbol{\theta}_{\mathrm{all}}}\mathcal{L}\in\mathbb{R}^{N_{\mathrm{obj}}\times 5}$ (sliced to $\boldsymbol{\theta}\in\mathbb{R}^{K\times M}$).
\State \textbf{Parallel for} each path $i\in\{0,\dots,N-1\}$ (1 GPU thread):
\State \quad $g_{a,i} \gets 0$ \Comment{In registers; $\mathbf{g}_a$ not materialized}
\State \quad \textbf{for} each active segment $[L_{\mathrm{lo}},L_{\mathrm{hi}}]$ of $\mathbf{L}_i$ \textbf{do}
\State \quad\quad \textbf{for} each overlapped fine cell $n$ \textbf{do}
\State \quad\quad\quad \textbf{if} $[L_n,L_n+\Delta L]\subseteq[L_{\mathrm{lo}},L_{\mathrm{hi}}]$ \textbf{then} \Comment{Interior cell}
\State \quad\quad\quad\quad $e^{-jk_0 L_n}\leftarrow e^{-jk_0 L_{n-1}}e^{-j\kappa}$ (resync / 64 cells)
\State \quad\quad\quad\quad Eval.\ $W_{i,n-1+m}$ ($m=0..3$) via~\eqref{eq:moments} \Comment{0 \texttt{sincos}}
\State \quad\quad\quad\quad $g_{a,i}\mathrel{+}=\sum_{m=0}^3 W_{i,n-1+m}^* g_{\mathrm{fine}}[p_i,n-1+m]$ \Comment{4 loads}
\State \quad\quad\quad \textbf{else} \Comment{Boundary cell ($\le 2$/seg.)}
\State \quad\quad\quad\quad Accum.\ $g_{a,i}\mathrel{+}=\sum_{m=0}^3 W_{i,n-1+m}^* g_{\mathrm{fine}}[p_i,n-1+m]$ via 16-pt GL16
\State \quad\quad\quad \textbf{end if}
\State \quad\quad \textbf{end for}
\State \quad \textbf{end for}
\State \quad Eval.\ $(\boldsymbol{\Gamma}^{(2)},\partial\boldsymbol{\Gamma}^{(2)})$; if $b_i=2$, eval.\ $(\mathbf{E}_{\mathrm{ref}}^{(1)},\partial\mathbf{E}_{\mathrm{ref}}^{(1)})$.
\State \quad $\mathbf{g}_{i,2} \gets \operatorname{Re}[g_{a,i}^*\,\partial a_i/\partial\boldsymbol{\theta}_{o_{i,2}}]$; accum.\ $\mathbf{g}_{i,2}$ into row $o_{i,2}$ (shared-mem if $N_{\mathrm{obj}}\le 32$, else \texttt{atomicAdd}).
\State \quad \textbf{if} $b_i=2$ \textbf{then} $\mathbf{g}_{i,1} \gets \operatorname{Re}[g_{a,i}^*\,\partial a_i/\partial\boldsymbol{\theta}_{o_{i,1}}]$; accum.\ $\mathbf{g}_{i,1}$ into row $o_{i,1}$. \textbf{end if}
\end{algorithmic}
\end{algorithm}

\subsection{Broadband Structural Dispersion and Material JVP}\label{sec:broadband3}
For finite-thickness coatings ($d>0$), the two-way propagation phase $\zeta(f)=e^{-2jk(f)qd}$ varies across the $591$\,MHz RF band ($6.16\%$ relative bandwidth), creating \textit{structural wave-propagation dispersion} even when intrinsic constitutive parameters $(\varepsilon_r',\tan\delta,\mu_r',\mu_r'')$ are frequency-constant over this narrow fractional band. (Modeling \textit{intrinsic constitutive dispersion} such as Debye/Lorentz or ferromagnetic Snoek resonance $\mu_r(f)$ in ultra-wideband SAR or resonant absorbers can be incorporated by evaluating $\varepsilon_r(f_r),\mu_r(f_r)$ at the three nodes, at the cost of additional relaxation parameters and heightened collinearity.) Instead of looping over dozens of subbands, we interpolate $a_i(\boldsymbol{\theta},f)$ in normalized baseband frequency $\xi_f=(f_{\mathrm{bb}}-B/2)/(B/2)\in[-1,1]$, evaluating layered reflections $\boldsymbol{\Gamma}(\boldsymbol{\theta},k_r)$ and the linear PO factor $k_r/k_0$ at three nodes $(f_-,f_c,f_+)=(f_0,f_0+B/2,f_0+B)$ while keeping the $6.16\%$-bandwidth Kirchhoff roughness factor frozen at $k_0$ inside $\gamma_i$:
\begin{equation}
a_i(\boldsymbol{\theta}, f) \approx \sum_{r=0}^{2}\beta_{i,r}\xi_f^r, \quad
s_{\mathrm{raw}} = s_{\mathrm{bg}} + \sum_{r=0}^{2} \mathcal{F}_{\mathrm{aa}}^{(r)}\!\big(S_{\mathrm{fine}}^{(r)}\big),
\label{eq:bb3_echo}
\end{equation}
scattering $(\beta_{i,0},\beta_{i,1},\beta_{i,2})$ inside \textit{one shared GL16 geometry pass} and weighting $\mathcal{F}_{\mathrm{aa}}^{(r)}$ by $\xi_f^r S_{\mathrm{tx}}(f)H_{\mathrm{aa}}(f)$. Its exact discrete adjoint contracts all three grids simultaneously in one fused GL16 gather pass. A matching GPU forward-mode material JVP ($\delta a_i(f)\to\delta I_{\mathrm{SLC}}=(\mathcal{I}\circ\mathcal{D})(\delta\mathbf{a})$) enables matrix-free Gauss--Newton curvature products without ever forming dense Jacobians.

\subsection{Robust Matrix-Free Inversion (RS-TGN)}\label{sec:rstgn}
Standard L2-loss first-order solvers struggle on coherent SAR inversion because heavy-tailed $K$-clutter and ray-discretization outliers corrupt squared residuals, while strong $\varepsilon_r'$--$\tan\delta$ curvature coupling~\cite{metivier2013fwi} slows first-order convergence. To overcome both issues, RS-TGN minimizes over normalized coordinates $\mathbf{u}\in[0,1]^{K\times M}$ across $V$ views:
\begin{equation}
\min_{\mathbf{u}\in[0,1]^{K\times M}}\; \sum_{v=1}^{V}\sum_{x\in\Pi_{\mathrm{ROI}}^{(v)}} \rho_{\nu_t}\!\big(r_x^{(v)}(\alpha_v)\big) + \mathcal{R}_{\mathrm{GTV}}(\mathbf{u}),
\label{eq:rstgn_obj}
\end{equation}
combining three components:
\begin{enumerate}
    \item \textbf{Log-scaled parameterization}: $\varepsilon_r'$ maps linearly on $[l_j,h_j]$ while positive attenuation/thickness variables map logarithmically ($\theta_j = l_j(h_j/l_j)^{u_j}$) to equalize gradient sensitivity across orders of magnitude.
    \item \textbf{Adaptive complex Student-$t$ M-estimation and optional phase elimination}: With per-view normalization $s_v=\|\Pi_{\mathrm{ROI}}^{(v)}I_{\mathrm{obs}}^{(v)}\|_2$, normalized prediction $y_x^{(v)} = I_{\mathrm{SLC},x}^{(v)}/s_v$, observation $b_x^{(v)} = I_{\mathrm{obs},x}^{(v)}/s_v$, and unit-modulus phase $\alpha_v=e^{j\phi_v}$ ($\alpha_v\equiv 1$ in fixed-phase mode), let $r_x^{(v)}(\alpha_v) = \alpha_v y_x^{(v)} - b_x^{(v)}$ and
    \begin{equation}
    \rho_{\nu_t}(r_x^{(v)}) = \frac{\nu_t + 2}{2}\hat{\sigma}_v^2 \log\!\left(1 + \frac{|r_x^{(v)}|^2}{\nu_t\hat{\sigma}_v^2}\right),
    \label{eq:student_t}
    \end{equation}
    with $\nu_t=2$, per-view robust scale $\hat{\sigma}_v=\max\!\big(\operatorname{median}_{x}(|r_x^{(v)}|)/\sqrt{\ln 2},\, 10^{-3}|\Pi_{\mathrm{ROI}}^{(v)}|^{-1/2}\big)$ frozen during inner PCG/line search, and adaptive pixel weights $w_x^{(v)} = (\nu_t+2)/(\nu_t + |r_x^{(v)}|^2/\hat{\sigma}_v^2)$ ($\mathbf{W}_v=\operatorname{diag}(w_x^{(v)})$)~\cite{ollila2012complex}. Under unknown inter-pass phase offsets~\cite{wahl1994pga}, optional phase elimination iterates $\alpha_v \leftarrow \exp\!\big(j\angle\sum_x w_x^{(v)} (y_x^{(v)})^* b_x^{(v)}\big)$ to convergence of $\operatorname{Im}\!\big\{\alpha_v^*\sum_x w_x^{(v)} (y_x^{(v)})^* r_x^{(v)}(\alpha_v)\big\}=0$ (re-estimated at line-search trials with $\hat{\sigma}_v$ frozen). By the envelope theorem, $g_{y^{(v)}} = \alpha_v^*\mathbf{W}_v r^{(v)}(\alpha_v)$ and the adjoint seed entering~\eqref{eq:adjoint_chain} is $g_{I_{\mathrm{SLC}}^{(v)}} = g_{y^{(v)}}/s_v$ (verified to $10^{-11}$ vs.\ frozen-scale FD), while freezing $\alpha_v$, $\mathbf{W}_v$, and $\hat{\sigma}_v$ inside inner PCG yields an approximate frozen-phase GN curvature.
    \item \textbf{Charbonnier graph-TV and annealed Sobolev-preconditioned PCG-GN}: Given symmetrized undirected patch-centroid 3-NN edges $\mathcal{E}=\{(k,l):l\in\mathcal{N}_3(k)\lor k\in\mathcal{N}_3(l)\}$ with unweighted symmetric Laplacian $\mathbf{L}$ ($a_{kl}=1$), the edge-preserving prior~\cite{charbonnier1997deterministic} $\mathcal{R}_{\mathrm{GTV}}(\mathbf{u}) = \lambda_{\mathrm{tv}}\sum_j\sum_{(k,l)\in\mathcal{E}} a_{kl}(\sqrt{(u_{k,j}-u_{l,j})^2+\epsilon^2}-\epsilon)$ induces column-wise lagged-diffusivity Laplacians $\mathbf{L}_{\omega,j}$ with edge weights $a_{kl}/\sqrt{(u_{k,j}-u_{l,j})^2+\epsilon^2}$. Letting $J_u$ denote the stacked multi-view Jacobian $\partial y/\partial\mathbf{u}$ (absorbing $\partial\boldsymbol{\theta}/\partial\mathbf{u}$ and $1/s_v$) and $\mathbf{W}=\operatorname{blkdiag}(\mathbf{W}_v)$, each outer step ($\le 7$) solves the Bertsekas projected active-set system ($\mathcal{A}=\{m:(u_m\le 10^{-12}, g_{u,m}>0)\text{ or }(u_m\ge 1-10^{-12}, g_{u,m}<0)\}$) on free coordinates via truncated PCG ($\le 5$ iterations, tol $0.08$):
    \begin{equation}
    \big(\operatorname{Re}(J_u^H \mathbf{W} J_u) + \lambda_{\mathrm{tv}}\mathbf{L}_{\omega} + \eta\,\operatorname{diag}(\hat{\mathbf{d}})\big)\,\Delta\mathbf{u} = -\mathbf{g}_u,
    \label{eq:rstgn_sys}
    \end{equation}
    with Marquardt damping $\eta_0=2\times 10^{-2}$ ($\times 0.5$ full step, $\times 1.5$ shortened, $\times 5$ rejected in $[10^{-5},10^2]$), 4-probe Rademacher--Hutchinson diagonal $\hat{\mathbf{d}}$ clamped at $\max(10^{-3}\operatorname{median}(\hat{\mathbf{d}}),10^{-12})$ (refreshed every 4 outer steps), step cap $|\Delta u_m|\le 0.45$, projected Armijo backtracking ($c_1=10^{-4}$), and $K\times K$ column preconditioner $(\operatorname{diag}((1+\eta)\hat{\mathbf{d}}_j) + \lambda_{\mathrm{sob}}^{(k)} m_j\mathbf{L} + \lambda_{\mathrm{tv}}\mathbf{L}_{\omega,j})^{-1}$ where $m_j=\operatorname{median}(\hat{\mathbf{d}}_j)$ and $\lambda_{\mathrm{sob}}^{(k)}:1.0\to 0$ is cosine-annealed~\cite{nicolet2021large}.
\end{enumerate}
For unphased measured SAR (Section~\ref{sec:disc_sample}),~\eqref{eq:rstgn_obj} is replaced by a multi-scale Huber log-magnitude loss $\mathcal{L}_{\mathrm{log\text{-}mag}}$ ($\delta=6.0$\,dB, Gaussian blur scales $\sigma\in\{1.5,0.75,0\}$\,px over gain-aligned $20\log_{10}|I_{\mathrm{SLC}}|$) composed with differentiable 2-D bicubic resampling (\texttt{grid\_sample}) parameterized by two shared sub-pixel shifts $\boldsymbol{\xi}=(\Delta y,\Delta x)\in[-2,2]^2$\,px.

\section{Experimental Validation}\label{sec:exp}
Table~\ref{tab:radar_params} lists the X-band spotlight SAR parameters used throughout (Section~\ref{sec:disc_sample} uses $\mathrm{PRF}=220$\,Hz, $N_p=246$ for AFRL SAMPLE). Parameter accuracy is measured by mean relative error $\mathrm{MRE}(\mathcal{S}) = \frac{1}{|\mathcal{S}|}\sum_{(k,j)\in\mathcal{S}} |\hat{\theta}_{k,j}-\theta_{k,j}^*|/|\theta_{k,j}^*|$, while image fidelity is quantified by relative complex ROI/SLC error $\|\Pi_{\mathrm{ROI}}(I_{\mathrm{SLC}}-I_{\mathrm{obs}})\|_2/\|\Pi_{\mathrm{ROI}}I_{\mathrm{obs}}\|_2$, complex correlation $|\rho|=|\langle\Pi_{\mathrm{ROI}}I_{\mathrm{SLC}},\Pi_{\mathrm{ROI}}I_{\mathrm{obs}}\rangle|/(\|\Pi_{\mathrm{ROI}}I_{\mathrm{SLC}}\|_2\|\Pi_{\mathrm{ROI}}I_{\mathrm{obs}}\|_2)$, $40$\,dB log-magnitude PSNR and SSIM, and gain-invariant log-magnitude ROI RMSE (dB) on unphased measured chips. We organize validation into four tiers: (A)~numerical and independent full-wave correctness, (B)~spatial EM and dispersive coating inversion, (C)~computational efficiency and scaling, and (D)~robustness under mismatch, unknown clutter, and withheld-aspect prediction. Physical identifiability limits, geometric/phase mismatch, and unphased measured SAR are examined separately in Section~\ref{sec:disc}.

\begin{table}[!t]
\centering
\caption{Radar, Geometry, and Coherent Imaging Parameters}
\label{tab:radar_params}
\footnotesize
\setlength{\tabcolsep}{3.0pt}
\begin{tabular*}{\columnwidth}{@{\extracolsep{\fill}}ll@{}}
\toprule
Parameter & Value / Specification \\
\midrule
Carrier $f_0$ / Polarization & $9.6$\,GHz / HH (VV in Secs.~\ref{sec:exp_rob}, \ref{sec:disc_ident}) \\
Bandwidth $B$ / Pulse Width $T_p$ & $591$\,MHz / $1.0$\,\textmu s \\
Sample Rate $f_s$ / Sub-Area & $738.75$\,MHz ($O_s=16$, GL16) / $0.04$\,m$^2$\textsuperscript{a} \\
PRF / CPI ($N_p$) & $180$\,Hz / $1.12$\,s ($202$ pulses)\textsuperscript{a} \\
Depression $\vartheta_{\mathrm{dep}}$ / Heading & $15^\circ$ / $35^\circ$ (multi-aspect in Sec.~\ref{sec:exp_rob}) \\
Platform Speed $v$ / Altitude & $20$\,m/s / $95$\,m \\
Aperture / Focusing & $0.3$\,m$\times$$0.3$\,m ($\mathrm{sinc}$) / 64-tap BP, Taylor \\
Grid / $\Pi_{\mathrm{ROI}}$ / NESZ & $128^2$ ($0.202$\,m) / $64^2$ / $-39$\,dB \\
\bottomrule
\multicolumn{2}{@{}p{\columnwidth}@{}} {\scriptsize\textsuperscript{a}$A_{\mathrm{sub}}=0.04$\,m$^2$ on T-72/BMP-2; $0.25$\,m$^2$ on 501{,}996-facet BTR-70 (coarsening only ground facets, zero buffer overflow); $\mathrm{PRF}=220$\,Hz ($N_p=246$) on SAMPLE.}
\end{tabular*}
\end{table}

\subsection{Numerical and Physical Verification}\label{sec:exp_verif}
\begin{figure*}[!t]
\centering
\includegraphics[width=\textwidth]{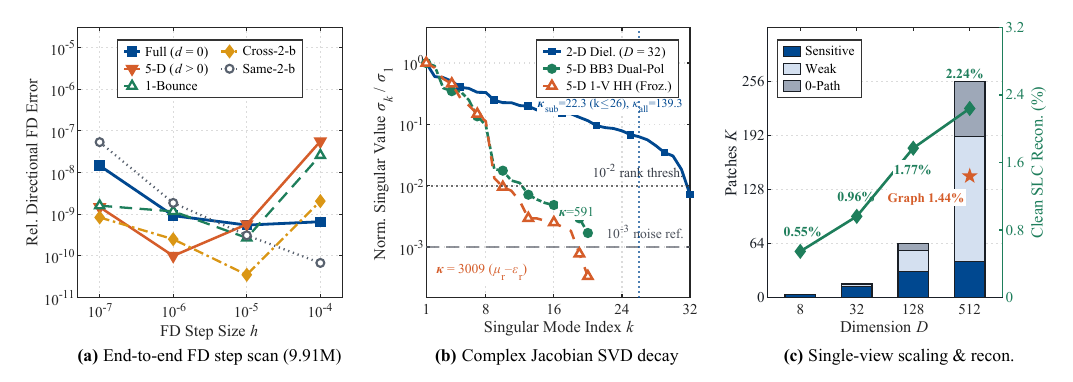}
\caption{Gradient verification, complex-Jacobian identifiability, and single-view scaling on T-72. (a) End-to-end central-FD scan ($9.91$M paths) across all scattering and coating branches. (b) Normalized complex-Jacobian singular values ($\sigma_k/\sigma_1$) for $D=32$ dielectric half-space ($\kappa_{\mathrm{sub}}=22.3$, $\kappa_{\mathrm{all}}=139.3$), single-view 5-D magnetic coating ($\kappa=3009$), and Fisher-selected 4-acquisition dual-pol broadband3 5-D coating ($\kappa=591$). (c) Single-view scaling ($D=8$--$512$) patch observability and clean ROI SLC error ($0.55\%$--$2.24\%$; $1.44\%$ with mesh-graph prior).}
\label{fig:dir1_scale}
\end{figure*}

\textbf{FP64 Operator \& Adjoint Verification}: Table~\ref{tab:verify_ledger} compiles the 10-row FP64 verification ledger across all individual operators and end-to-end branches (Fig.~\ref{fig:dir1_scale}(a), $9.91$M paths). Against a converged 72-subband wideband reference on $K=4$ 5-D magnetic coatings, broadband3~\eqref{eq:bb3_echo} cuts forward ROI SLC error from $5.274\%$ (carrier-frozen) to $0.0118\%$ ($447\times$) at $1.30\times$ step latency ($992.1$ vs.\ $762.3$\,ms).

\begin{table*}[!t]
\centering
\caption{Complete FP64 Operator, Adjoint Inner-Product, JVP--VJP, and End-to-End Finite-Difference Verification Ledger}
\label{tab:verify_ledger}
\footnotesize
\setlength{\tabcolsep}{3.0pt}
\begin{tabular*}{\textwidth}{@{\extracolsep{\fill}}lllc@{}}
\toprule
Verification Stage & Scope / Test Configuration & Metric & Measured Error \\
\midrule
Local TE/TM Fresnel--PO & 70 cases (1-b.\ TE/TM + 2-b.\ dihedral, $6$--$15$\,GHz) & Max rel.\ field vs.\ Python & $1.27\times 10^{-15}$ \\
Local 5-D analytical derivs.\ & Same 70 cases ($d=0$ \& $d>0$, 5-D) & Max rel.\ grad.\ vs.\ FD & $9.98\times 10^{-9}$ \\
GL16 moment rearrangement & Interior cell~\eqref{eq:moments} vs.\ direct 16-pt GL16 & Max rel.\ difference & $3.14\times 10^{-16}$ \\
Resident fast-trig BP $\mathcal{B}$ & $\langle y,\mathcal{B}x\rangle=\langle\mathcal{B}^H y,x\rangle$ ($128^2$ grid, $N_p=202$) & Rel.\ inner-product err. & $1.07\times 10^{-15}$ \\
Fused GL16 VJP vs.\ CPU & Linear chain $\mathcal{I}\circ\mathcal{D}$ on $9.92$M-path T-72 & Max rel.\ grad.\ / inner-prod. & $4.14\times 10^{-15}$ \\
Broadband3 5-D JVP--VJP & $\langle J_{\mathrm{BB3}}\mathbf{p}, \mathbf{g}\rangle = \langle \mathbf{p}, J_{\mathrm{BB3}}^H\mathbf{g}\rangle$ ($K=4, D=20$) & Rel.\ inner-product err. & $7.92\times 10^{-16}$ \\
End-to-end 1-bounce ($d=0$) & T-72 $K=16$ ($3.10$M active paths, $h=10^{-5}$) & Directional central-FD & $2.69\times 10^{-10}$ \\
End-to-end cross-obj.\ 2-b.\ & T-72 $K=16$ ($2.91$M active paths, $h=10^{-5}$) & Directional central-FD & $3.51\times 10^{-11}$ \\
End-to-end same-obj.\ 2-b.\ & T-72 $K=16$ ($3.90$M active paths, $h=10^{-5}$) & Directional central-FD & $6.75\times 10^{-11}$ \\
End-to-end full 1+2-b.\ & T-72 $d=0$ ($9.91$M) / 5-D $d>0$ HH \& VV ($K=4$) & Central-FD ($h=10^{-6}$) & $6.19\times 10^{-10}$ / $2.83$--$6.75\times 10^{-10}$ \\
\bottomrule
\end{tabular*}
\end{table*}

\textbf{Independent 2-D Full-Wave IBC-MoM Dihedral}: Against an independent 2-D $\mathrm{TM}_z$ coupled-current IBC-MoM solver on a coated right-angle dihedral ($L=0.60$\,m, $d=2.0$\,mm, $41$ frequencies across $591$\,MHz, $41$ azimuths over $25^\circ$--$65^\circ$, $39$\,dB SNR; $12.99\%$ mean full-wave vs.\ SBR--PO complex-SLC discrepancy from edge diffraction and higher-order bounces), we test five true coated-dihedral pairs $(\varepsilon_r',\tan\delta)\in\{(5.5,0.25),(8.0,0.40),(11.0,0.18),(6.8,0.55),(9.5,0.30)\}$ (where $\sqrt{|\varepsilon_r|}\ge 2.3$ and $k_0 d=0.40$ satisfy first-order Leontovich IBC validity) from a blind mid-box initialization using 61-evaluation projected L2-Adam. Full 1+2-bounce VJP recovers $(\varepsilon_r',\tan\delta)$ to $6.26\%\pm 2.21\%$ ($\varepsilon_r'=3.13\%$, $\tan\delta=9.38\%$) vs.\ $11.64\%\pm 10.77\%$ for 1-Bounce VJP and $36.65\%\pm 23.71\%$ for Mag.-Only VJP.

\textbf{Independent 3-D Full-Wave Coated PEC Sphere (Aden--Kerker Mie Series)}: To verify 3-D curved-surface wideband dispersion without inverse crime, we synthesize independent 3-D full-wave wideband raw echoes directly from the radar trajectory and exact monostatic Aden--Kerker Mie series~\cite{aden1951scattering} for a PEC-backed coated sphere of outer radius $b=0.50$\,m ($k_0 b\approx 100.6$ at $9.6$\,GHz; bare PEC Mie RCS matches $\pi b^2$ to $0.1\%$, and the coated/PEC Mie ratio differs from planar Fresnel by $0.174\%$ due to curvature/creeping waves) with true coating $d=2.0$\,mm, $\varepsilon_r'=6.0$, $\tan\delta=0.35$. Calibrating a single complex radiometric scalar once on the bare PEC sphere ($4.38\%$ bare-PEC SBR--PO vs.\ Mie SLC discrepancy) and inverting $(d,\tan\delta)$ from a blind initialization ($d=0.8$\,mm, $\tan\delta=0.70$) on a 5{,}120-triangle sphere mesh ($4.46\%$ BB3 vs.\ $6.94\%$ carrier-frozen forward SLC discrepancy) yields: \textbf{BB3 RS-TGN} recovers $d=2.024$\,mm ($1.22\%$ error, $0.024$\,mm MAE) and $\tan\delta=0.312$ ($10.81\%$ error), outperforming carrier-frozen RS-TGN ($d=2.088$\,mm / $4.39\%$, $3.6\times$ worse; $\tan\delta=0.290$ / $17.07\%$) and phase-blind Mag.-Only VJP ($d=1.630$\,mm / $18.50\%$, $\tan\delta=0.892$ / $154.9\%$). Removing bare-PEC phase calibration via analytical GO amplitude scaling plus scalar Phase-VarPro $\alpha_v$ stalls near initialization ($d=0.8$\,mm), because on a single-material isolated sphere the free scalar $\alpha_v$ absorbs the carrier coating phase $e^{-2jk_0 q d}$; recovering $d$ without an external phase reference requires multi-material relative phase contrast (as in Section~\ref{sec:exp_inv}).

\begin{figure*}[!t]
\centering
\includegraphics[width=\textwidth]{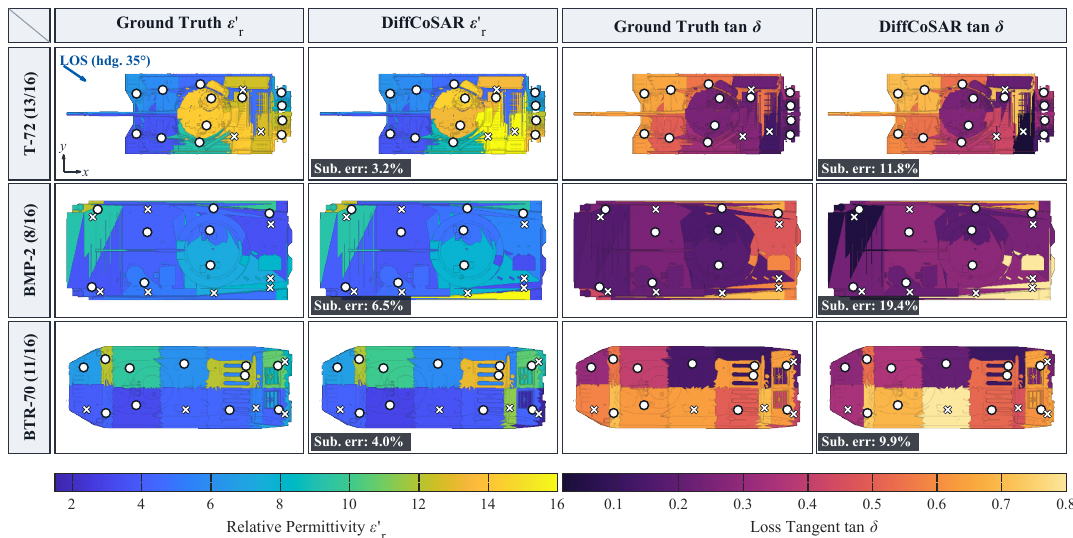}
\caption{Top-down vehicle-frame ($x$--$y$) spatial ground-truth vs.\ DiffCoSAR recovered $\varepsilon_r'$ (cols.~1--2) and $\tan\delta$ (cols.~3--4) across $K=16$ patches for the median-error trial of T-72 ($13/16$ sensitive), BMP-2 ($8/16$), and BTR-70 ($11/16$). Blue arrow: right-looking radar LOS ($\vartheta_{\mathrm{dep}}=15^\circ$, heading $35^\circ$); white circles: energy-sensitive patches; crosses: lower-sensitivity patches; badges: sensitive-subset MRE.}
\label{fig:spatial_rec}
\end{figure*}

\subsection{Spatial Electromagnetic Parameter Inversion}\label{sec:exp_inv}
\textbf{Three-Vehicle $D=32$ Half-Space Inversion (Ideal Clutter Cancellation Diagnostic)}: We partition three AFRL vehicles into $K\in\{4,16,64,256\}$ disjoint patches via recursive median KD-tree splitting of triangle centroids along the longest bounding-box axis. For $K=16$ ($D=32$), $\boldsymbol{\theta}_k=(\varepsilon_{r,k}',\tan\delta_k)\in[1.5,16.0]\times[0.02,0.80]$ follows smooth low-frequency sinusoidal spatial fields of normalized 3-D patch centroids ($\mathrm{NESZ}=-39$\,dB) initialized blindly from $u_{k,j}\sim\mathcal{U}[0.15,0.85]$. To isolate physical multi-bounce and phase-gradient differences cleanly before introducing unknown clutter and second-order RS-TGN in Section~\ref{sec:exp_rob}, this diagnostic benchmark shares $s_{\mathrm{bg}}$ and runs equal-budget (61-evaluation) first-order projected L2-Adam ($\mathrm{lr}=0.07\to 0.007$) across all gradient arms vs.\ 30-pair SPSA~\cite{spall1992spsa}. Pre-optimization patch observability (independent of ground truth) evaluates the ROI-energy gradient norm $s_k=\|\nabla_{\mathbf{u}_k}\|\Pi_{\mathrm{ROI}}I_{\mathrm{SLC}}(\mathbf{0.5})\|_2^2\|_2$ at $\mathbf{u}=\mathbf{0.5}$, classifying patches as \textit{Sensitive} ($s_k\ge 0.01\max_j s_j$), \textit{Weak} ($>0$ paths, $s_k<0.01\max_j s_j$), or \textit{0-Path} (shadowed). While $s_k$ can theoretically under-report phase-only modulation or layover sign cancellations compared to the coherent Fisher diagonal $\hat{\mathbf{d}}=\operatorname{diag}(\operatorname{Re}(J_u^H J_u))$, on T-72 $K=16$ it agrees on $13/16$ patches with $\sqrt{\hat{d}_k}$ (the remaining 3 rear-shadowed patches carry weak phase sensitivity). Table~\ref{tab:multiveh_k16} and Fig.~\ref{fig:spatial_rec} compare four methods across T-72 ($138{,}533$ facets, $N_{\mathrm{tr}}=10$), BMP-2 ($5{,}277$ facets, $N_{\mathrm{tr}}=5$), and BTR-70 ($501{,}996$ facets, $N_{\mathrm{tr}}=5$): DiffCoSAR (full 1+2-bounce coherent VJP), 1-Bounce VJP (2-bounce gradient zeroed), Mag.-Only VJP, and SPSA. DiffCoSAR wins $19/20$ trials vs.\ 1-Bounce VJP and $20/20$ vs.\ Mag.-Only VJP and SPSA (all Holm-adjusted T-72 paired $t$-test $p<0.026$; vs.\ Mag.-Only $-14.89$\,pp, $p=9.82\times 10^{-6}$, $\tan\delta$ parity $r=0.95$ vs.\ $0.66$). On steep-hulled BMP-2, zeroing 2-bounce gradients degrades recovery ($68.99\%$ vs.\ $13.20\%$), showing the need for target--ground dihedral adjoints. Replacing Adam with L-BFGS-B on T-72 ($N_{\mathrm{tr}}=10$) further lowers subset MRE to $7.63\%\pm 2.53\%$ ($\varepsilon_r'=3.52\%$).

\begin{table}[!t]
\centering
\caption{Three-Vehicle $D=32$ ($K=16$) Spatial Complex-EM Inversion (Top: Sensitive-Subset $\mathrm{MRE}\pm 1$\,SD; Bottom: All-32 / Clean ROI Error, \%)}
\label{tab:multiveh_k16}
\setlength{\tabcolsep}{2.8pt}
\footnotesize
\begin{tabular}{@{}lllll@{}}
\toprule
Vehicle ($N_{\mathrm{tr}}$) & DiffCoSAR & 1-Bounce VJP & Mag.-Only VJP & SPSA \\
\midrule
\multirow{2}{*}{T-72 (10)} & \textbf{8.06$\pm$1.91} & 9.71$\pm$2.58 & 22.95$\pm$5.91 & 59.07$\pm$20.80 \\
 & \textbf{(13.67/1.11)} & (15.99/1.60) & (28.95/3.86) & (55.81/14.05) \\
\addlinespace[2pt]
\multirow{2}{*}{BMP-2 (5)} & \textbf{13.20$\pm$2.66} & 68.99$\pm$23.32 & 26.63$\pm$7.59 & 66.02$\pm$23.18 \\
 & \textbf{(35.17/1.36)} & (63.96/15.56) & (43.65/3.10) & (62.16/13.32) \\
\addlinespace[2pt]
\multirow{2}{*}{BTR-70 (5)} & \textbf{7.45$\pm$2.37} & 11.82$\pm$5.48 & 21.04$\pm$10.84 & 48.91$\pm$20.50 \\
 & \textbf{(17.55/1.39)} & (21.47/1.97) & (29.35/10.01) & (49.75/17.54) \\
\bottomrule
\end{tabular}
\end{table}

\textbf{4-View Dispersive PEC-Backed Coating ($d>0$, 72-Subband Truth)}: To validate finite-thickness coatings without BB3 inverse crime, we synthesize 4-view coated T-72 observations ($\varepsilon_r'=6.0,\mu_r=1$; 2 turret thick-absorber patches $d=2.6$\,mm, $\tan\delta=0.45$, $|\Gamma|\approx 0.49$; 14 hull thin-paint patches $d=0.9$\,mm, $\tan\delta=0.15$, $|\Gamma|\approx 0.97$--$0.996$ [$0.996$ at normal incidence, $0.981$ at $60^\circ$ TM, $0.967$ at $75^\circ$ TM, $>0.995$ TE]) from the \textit{converged 72-subband exact wideband forward synthesis} (mean BB3 vs.\ 72-subband discrepancy $0.0046\%$ vs.\ $4.48\%$ for carrier-frozen, $974\times$ reduction) plus exact unknown $K$-clutter. Table~\ref{tab:coat72} reports matched-budget ($275.1$\,s ceiling) recovery across $N=5$ random blind initializations: BB3 RS-TGN+TV achieves $2.04\%\pm 0.03\%$ ($0.019$\,mm MAE) global thickness error and $0.09\%\pm 0.00\%$ ($0.002$\,mm) / $0.82\%\pm 0.01\%$ $(d,\tan\delta)$ on the absorbing turret, cutting thickness error by $2.3\times$ globally ($31\times$ on turret) vs.\ carrier-frozen RS-TGN+TV, cutting global $\tan\delta$ error by $2.4\times$ vs.\ first-order BB3 St.-$t$ Adam+TV ($185.4\%\to 78.4\%$), and reducing thickness SD by $18\times$ ($\pm 0.03\%$ vs.\ $\pm 0.55\%$). On the 14 weakly observable thin hull patches ($\tan\delta^*=0.15$), blind initialization averages $0.475$: L2-Adam drifts to $\overline{\tan\delta}=0.682$ under clutter, St.-$t$ Adam remains near initialization ($0.463$), BB3 RS-TGN descends halfway ($0.285$) until weak $\tan\delta$ gradients balance residual clutter, whereas unmodeled dispersion in CF shifts $\overline{\tan\delta}$ downward ($0.149$) as an empirical trade-off at the cost of $2.2\times$ worse hull thickness ($5.00\%$ vs.\ $2.31\%$), and Mag.-Only exhibits high seed variance ($\pm 20.1\%$) and $2\times$ worse turret loss ($20.3\%$ vs.\ $9.86\%$ for BB3 VarPro under $\pm 180^\circ$ phase offsets).

\begin{table*}[!t]
\centering
\caption{4-View Dispersive PEC-Backed Coating ($d>0$) Inversion on Converged 72-Subband Ground Truth ($N=5$ Blind Seeds, $+$ Unknown $K$-Clutter, $T_{\mathrm{eq}}=275.1$\,s, Mean $\pm$ 1\,SD \%)}
\label{tab:coat72}
\scriptsize
\setlength{\tabcolsep}{2.4pt}
\begin{tabular*}{\textwidth}{@{\extracolsep{\fill}}lcccccc@{}}
\toprule
 & \multicolumn{2}{c}{All-16 Patches} & \multicolumn{2}{c}{Turret (2 Patches, Thick Absorber)} & \multicolumn{2}{c}{Hull (14 Patches, Thin Paint)} \\
\cmidrule(lr){2-3}\cmidrule(lr){4-5}\cmidrule(lr){6-7}
Method (with C2 TV) & $d$ (\%) & $\tan\delta$ (\%) & $d$ (\%) & $\tan\delta$ (\%) & $d$ (\%) & $\tan\delta$ (\%) \\
\midrule
BB3 L2-Adam+TV & 4.32$\pm$0.56 & 324.26$\pm$45.01 & 1.10$\pm$1.21 & 4.76$\pm$4.13 & 4.78$\pm$0.76 & 369.90$\pm$51.47 \\
BB3 St.-$t$ Adam+TV & 2.39$\pm$0.55 & 185.41$\pm$34.48 & 0.25$\pm$0.15 & 1.01$\pm$0.53 & 2.70$\pm$0.61 & 211.75$\pm$39.35 \\
CF RS-TGN+TV & 4.72$\pm$0.02 & \textbf{32.37$\pm$3.41} & 2.77$\pm$0.00 & 3.17$\pm$0.06 & 5.00$\pm$0.02 & \textbf{36.55$\pm$3.89} \\
\textbf{BB3 RS-TGN+TV} & \textbf{2.04$\pm$0.03} & 78.37$\pm$2.38 & \textbf{0.09$\pm$0.00} & \textbf{0.82$\pm$0.01} & \textbf{2.31$\pm$0.03} & 89.45$\pm$2.72 \\
\midrule
BB3 VarPro ($\pm 180^\circ$) & 18.08$\pm$6.74 & 40.76$\pm$5.10 & \textbf{1.62$\pm$0.59} & \textbf{9.86$\pm$3.22} & 20.43$\pm$7.61 & 45.17$\pm$6.27 \\
BB3 Mag.-Only VJP & \textbf{14.65$\pm$3.25} & \textbf{27.81$\pm$19.07} & 2.63$\pm$1.79 & 20.29$\pm$16.54 & \textbf{16.36$\pm$3.66} & \textbf{28.88$\pm$20.09} \\
\bottomrule
\end{tabular*}
\end{table*}

\subsection{Computational Efficiency and Scalability}\label{sec:exp_eff}
Scaling single-view T-72 to $D\in\{8,32,128,512\}$ using 61-evaluation projected L2-Adam (Fig.~\ref{fig:dir1_scale}(c)) maintains fresh-forward loop closure $\le 1.55\times 10^{-7}$ and clean ROI error $0.55\%$--$2.24\%$. At $D=512$ ($65$ shadowed, $148$ weak, $43$ sensitive patches), adding a 3-D vertex-shared mesh Laplacian ($\lambda_G=0.04$, $1{,}730$ edges) cuts all-512 MRE from $33.06\%$ to $10.40\%$ (clean ROI $1.44\%$, vs.\ $23.95\%$ for an unpreconditioned linear-box CG-GN baseline without RS-TGN's Sobolev preconditioner or log-scaling); on a piecewise-constant per-part truth, $\lambda_G=0.04$ reduces error from $80.11\%$ to $26.87\%$ (cutting cross-part edges changes error by $\le 1.7$\,pp). On a matched $D=32$ instance, $10\times$-budget tuned Adam-SPSA (601 evals, $188.2$\,s) reaches $24.54\%$, whereas coherent VJP crosses $24.54\%$ in $9$ steps ($7.04$\,s, $26.8\times$ faster to equal accuracy) and reaches $8.01\%$ in $42.5$\,s.

\begin{figure}[!t]
\centering
\includegraphics[width=\columnwidth]{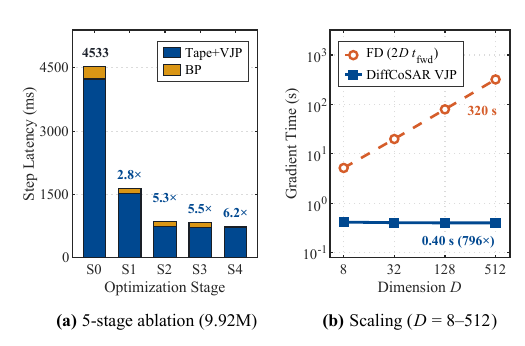}
\caption{(a) Five-stage cumulative latency waterfall on RTX~4090\,D ($9.92$M paths): `S0' unoptimized ($4532.7$\,ms), `S1' +GL16 moments ($1647.4$\,ms), `S2' +zero-copy cuFFT ($849.3$\,ms), `S3' +fused VJP ($826.9$\,ms), and `S4' +resident fast-trig BP ($731.4$\,ms, $6.20\times$). (b) Measured 1-step GPU VJP backward time ($\approx 0.40$\,s, $796\times$ faster at $D=512$) vs.\ estimated central-FD time ($2D\,t_{\mathrm{fwd}}$) across $D=8$--$512$.}
\label{fig:gpu_bench}
\end{figure}

On an RTX~4090\,D (Fig.~\ref{fig:gpu_bench}), one-time tape build/VRAM scales linearly ($16.0$\,s/$0.58$\,GB BMP-2, $77.1$\,s/$1.92$\,GB T-72, $287.7$\,s/$7.52$\,GB BTR-70). The five cumulative optimization stages in Fig.~\ref{fig:gpu_bench}(a) reduce step latency from `S0' unoptimized ($4532.7$\,ms) through `S1' +GL16 moments ($1647.4$\,ms, $2.75\times$), `S2' +zero-copy cuFFT ($849.3$\,ms, $5.34\times$), `S3' +fused VJP ($826.9$\,ms, $5.48\times$), to `S4' +GPU-resident fast-trig BP ($731.4$\,ms, $6.20\times$; standalone warm-cache median $721.3$\,ms, $6.28\times$, $10.1$\,ms run-to-run spread; BP $6.15\times$ faster than checkpointed PyTorch FP64 BP), while 1-step GPU VJP backward stays constant at $401$--$415$\,ms across $D=8$--$512$ ($796\times$ faster than estimated central FD at $D=512$).

\subsection{Robustness and Predictive Validation}\label{sec:exp_rob}
To test realistic non-ideal conditions without clutter priors ($s_{\mathrm{bg}}=0$, full $64\times 64$ rectangular $\Pi_{\mathrm{ROI}}$, unbiased sample SD), Table~\ref{tab:unified_rstgn} unifies five hard T-72 benchmarks under matched wall-clock budgets $T_{\mathrm{eq}}$ ($38$--$55$ cosine-annealed Adam steps with $\mathrm{lr}=0.05\to 0.005$, using $95.6\%$--$100\%$ of $T_{\mathrm{eq}}$): B1 ($2\times$ finer $0.02$\,m$^2$ ray tessellation, $27.39\%$ forward discrepancy; optional 4-point fractional visibility cuts $0.04\to 0.02$\,m$^2$ discrepancy from $29.94\%$ to $22.29\%$ with zero extra tape memory), B2 (combined 3-bounce + $0.02$\,m$^2$, $31.28\%$ discrepancy), A (unknown rough $K$-clutter at native $\mathrm{SCR}=-1.26$\,dB; scaling $\mathrm{SCR}\in\{-1.26,0,5,10\}$\,dB under L2-Adam yields $22.34\%,18.55\%,11.80\%,7.91\%$, and a geometry-derived target-footprint mask $\Pi_{\mathrm{mask}}$ of $\approx 446$ pixels lifts native SCR to $+10.90$\,dB and cuts L2 error to $17.64\%$), and 4-view $360^\circ$ discontinuous two-material recovery (2 turret patches at $(11.5,0.28)$, 14 hull patches at $(5.8,0.16)$, orthogonal HH views $\{35^\circ,125^\circ,215^\circ,305^\circ\}$, $40.5$M paths) without priors (C1, $N=5$) and with identical 3-NN Charbonnier graph-TV (C2, $N=10$, $\lambda_{\mathrm{tv}}=1.5\times 10^{-3},\epsilon=0.03$).

\begin{table*}[!t]
\centering
\caption{Unified Hard-Regime Benchmark Under Matched Wall-Clock Budgets (Full $64\times 64$ $\Pi_{\mathrm{ROI}}$, $s_{\mathrm{bg}}=0$, Unbiased Sample SD, MRE \%)}
\label{tab:unified_rstgn}
\scriptsize
\setlength{\tabcolsep}{1.6pt}
\begin{tabular*}{\textwidth}{@{\extracolsep{\fill}}lccccccc@{}}
\toprule
Benchmark ($N_{\mathrm{tr}}$) & $T_{\mathrm{eq}}$\,(s) & 1-Bounce & Mag.-Only & L2-Adam & St.-$t$ Adam & \textbf{RS-TGN} & Gain vs.\ L2 / St.-$t$ \\
\midrule
B1: $0.02$\,m$^2$ ($N=10$, obs-13\textsuperscript{a}) & 50.0 & 50.80$\pm$15.80 & 61.80$\pm$20.16 & 39.46$\pm$8.89 & 32.02$\pm$11.13 & \textbf{31.09$\pm$10.44} & $-8.37$ / $-0.93$\,pp ($10/10$) \\
B2: 3-b.+$0.02$\,m$^2$ ($N=10$, obs-13) & 50.2 & 65.40$\pm$20.94 & 57.79$\pm$6.63 & 41.78$\pm$6.75 & 36.21$\pm$10.22 & \textbf{34.73$\pm$11.35} & $-7.05$ / $-1.48$\,pp ($p{<}.05$) \\
A: Unk.\ Clutter ($N=10$, obs-13) & 51.3 & 21.90$\pm$5.16 & 53.21$\pm$9.47 & 23.33$\pm$6.55 & 17.02$\pm$3.79 & \textbf{15.72$\pm$2.76} & $-7.61$ / $-1.30$\,pp ($p{<}.02$) \\
C1: 4-View No Prior ($N=5$, All-32) & 173.3 & 39.65$\pm$1.06 & 71.71$\pm$5.95 & 41.90$\pm$2.59 & \textbf{36.67$\pm$2.60} & 37.92$\pm$\textbf{0.08} & $-3.97$ / $+1.25$\,pp ($31\times$ SD) \\
C2: 4-View + TV ($N=10$, All-32) & 158.0 & 19.57$\pm$1.57 & 44.76$\pm$2.38 & 27.74$\pm$2.01\textsuperscript{b} & 20.58$\pm$2.48\textsuperscript{b} & \textbf{19.77$\pm$0.04} & $-7.97$ / $-0.81$\,pp ($70\times$ SD) \\
\bottomrule
\multicolumn{8}{@{}p{\textwidth}@{}} {\scriptsize\textsuperscript{a}`obs-13': 13 energy-observable single-view T-72 patches ($26$ params); legacy 1-Bounce and Mag.-Only in B1/B2/A use L2-Adam ($N=3/3/5$ trials on identical scenes), and in C1/C2 use identical $T_{\mathrm{eq}}$ and C2 TV prior ($N=3$). Boldface highlights the best mean/SD among matched-$N$ coherent arms (L2-Adam, St.-$t$ Adam, RS-TGN); $31\times$/$70\times$ SD ratios use unrounded SDs. \textsuperscript{b}All C2 arms share $\lambda_{\mathrm{tv}}=1.5\times 10^{-3},\epsilon=0.03$; C2 RS-TGN+TV vs.\ L2+TV paired $t$-test $p=4.84\times 10^{-7}$, Wilcoxon $p=0.0020$; vs.\ St.-$t$+TV $p=0.326$.}
\end{tabular*}
\end{table*}

Two trends appear in Table~\ref{tab:unified_rstgn}: (1) switching from annealed L2-Adam to annealed Student-$t$ Adam drives the primary robustness drop across mismatch and unknown clutter (also explaining why unweighted L2 1-Bounce slightly edged L2-Adam on Benchmark~A: unmodeled native $-1.26$\,dB ground clutter is absorbed by 2-bounce target--ground gradients under L2 until Student-$t$ downweights clutter spikes; pairing 1-Bounce with Student-$t$ on A yields $19.07\%\pm 2.93\%$, worse than full 1+2-bounce RS-TGN's $15.72\%\pm 2.76\%$ by $3.35$\,pp); and (2) second-order RS-TGN adds statistically significant further mean reductions on B2 ($-1.48$\,pp vs.\ St.-$t$, $p=0.0438$) and A ($-1.30$\,pp vs.\ St.-$t$, $p=0.0161$; $10/10$ wins vs.\ L2 on B1 and A, $p\le 2.24\times 10^{-3}$) while cutting 4-view cross-initialization MRE spread by $31\times$--$70\times$ based on unrounded SDs ($19.77\%\pm 0.04\%$ across $N=10$ seeds, $44\times$ tighter than 1-Bounce+TV's $\pm 1.57\%$ and $10/10$ wins vs.\ L2+TV, $p=4.84\times 10^{-7}$).

\begin{figure*}[!t]
\centering
\includegraphics[width=\textwidth]{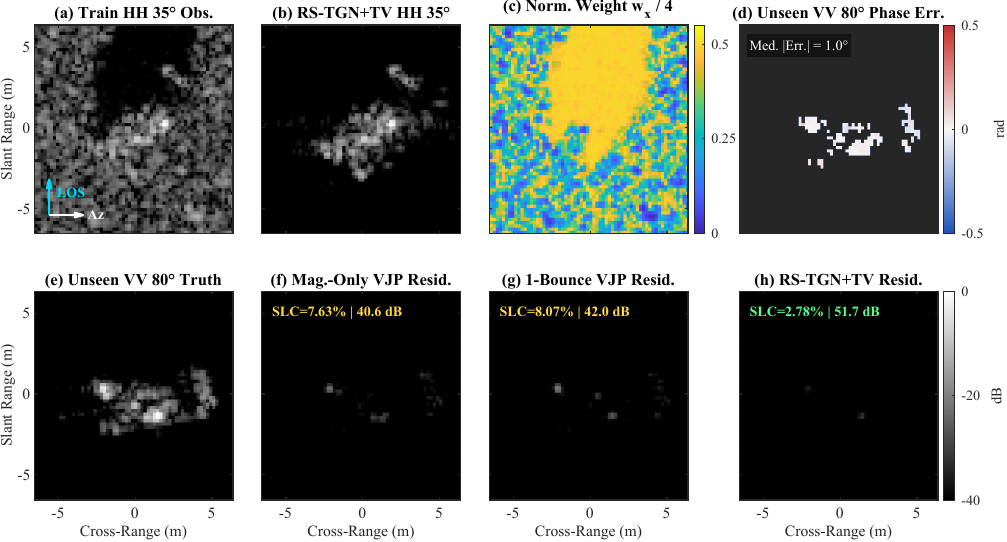}
\caption{Complex SAR imagery, adaptive Student-$t$ weighting, and withheld HH-to-VV polarization-transfer residual/phase validation on T-72 ($64\times 64$ ROI, $0.202$\,m/px). (a)~Observed cluttered training HH ($35^\circ$, $40$\,dB; `LOS'/`Az' arrows). (b)~RS-TGN+TV reconstructed HH. (c)~Normalized Student-$t$ pixel weight $w_x/(\nu_t+2)$, suppressing heavy-tailed $K$-clutter spikes while preserving target and shadow. (d)~Wrapped interferometric phase error $\angle(I_{\mathrm{SLC}}I_{\mathrm{obs}}^*)$ on withheld VV ($80^\circ$) target pixels ($>-25$\,dB; median $1.0^\circ$). (e)~Withheld VV truth. (f)--(h)~Withheld VV complex residuals $|I_{\mathrm{SLC}}-I_{\mathrm{obs}}|$ ($40$\,dB) for $\Pi_{\mathrm{mask}}$ no-prior baselines Mag.-Only VJP ($7.63\%$, $40.6$\,dB) and 1-Bounce VJP ($8.07\%$, $42.0$\,dB) vs.\ full-$\Pi_{\mathrm{ROI}}$ RS-TGN+TV ($2.78\%$, $51.7$\,dB).}
\label{fig:sar_viz}
\end{figure*}

\begin{figure*}[!t]
\centering
\includegraphics[width=\textwidth]{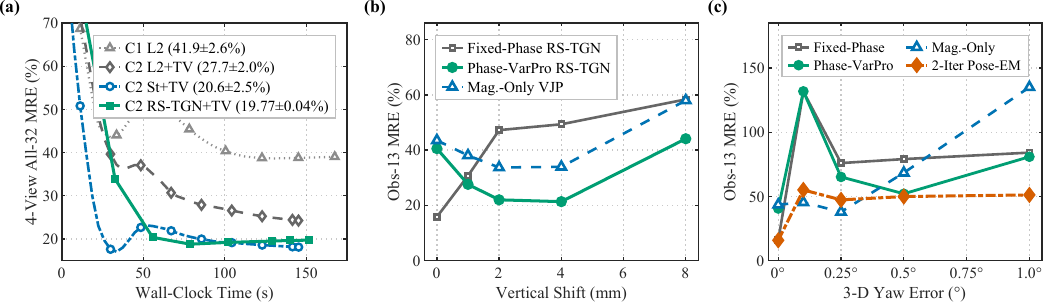}
\caption{(a) Wall-clock All-32 MRE trajectories on 4-view C2+TV (legend reports $N=5$ C1 / $N=10$ C2 mean $\pm 1$ SD). (b) Single-view T-72 obs-13 MRE under physical vertical elevation shift $\Delta z\in[0,8]$\,mm. (c) Single-view T-72 obs-13 MRE under 3-D yaw attitude error $\Delta\psi\in[0^\circ,1.0^\circ]$ (including the $0^\circ$ anchor and 2-iteration exact Pose-EM with tape refresh).}
\label{fig:taes_conv_att}
\end{figure*}

Freezing recovered 4-view parameters and evaluating fresh full forward runs on \textit{eight withheld acquisitions} ($\{80^\circ,170^\circ,260^\circ,350^\circ\}\times\{\mathrm{HH},\mathrm{VV}\}$, Table~\ref{tab:multiview_drt}) confirms that RS-TGN+TV achieves the lowest withheld SLC error ($3.40\%$ HH / $3.51\%$ VV) and highest PSNR ($51.48/49.85$\,dB, SSIM $0.9997$), outperforming all matched-prior C2+TV baselines (including $+4.84/+5.25$\,dB PSNR over 1-Bounce+TV and $+12.43/+11.93$\,dB over Mag.-Only+TV). Fig.~\ref{fig:sar_viz} visualizes the cluttered HH training view, the normalized Student-$t$ weights $w_x/4$ suppressing background $K$-clutter spikes, and withheld VV $80^\circ$ interferometric phase error (median $1.0^\circ$) and complex residuals ($2.78\%$ vs.\ $7.63\%$ Mag.-Only and $8.07\%$ 1-Bounce); Fig.~\ref{fig:taes_conv_att}(a) plots the corresponding wall-clock C2+TV convergence trajectories.

\begin{table*}[!t]
\centering
\caption{4-View $360^\circ$ Discontinuous Multi-Material Prediction at 8 Withheld Acquisitions (4 Azimuths $\times$ HH/VV; PSNR/SSIM on 40\,dB ROI)}
\label{tab:multiview_drt}
\footnotesize
\setlength{\tabcolsep}{3.2pt}
\begin{tabular*}{\textwidth}{@{\extracolsep{\fill}}lcccccccc@{}}
\toprule
 & \multicolumn{4}{c}{4 Withheld Azimuths (HH: $80^\circ,170^\circ,260^\circ,350^\circ$)} & \multicolumn{4}{c}{4 Withheld Azimuths \& Pol.\ (VV)} \\
\cmidrule(lr){2-5}\cmidrule(lr){6-9}
4-View Training Method (HH Only, $s_{\mathrm{bg}}=0$) & SLC Err.\ (\%) & $|\rho|$ & PSNR (dB) & SSIM & SLC Err.\ (\%) & $|\rho|$ & PSNR (dB) & SSIM \\
\midrule
Zero-Order SPSA (No Prior, $\Pi_{\mathrm{mask}}$) & 17.95 & 0.9888 & 33.80 & 0.9844 & 22.78 & 0.9829 & 32.57 & 0.9837 \\
Mag.-Only VJP (No Prior, $\Pi_{\mathrm{mask}}$) & 9.20 & 0.9969 & 38.60 & 0.9948 & 11.44 & 0.9948 & 37.33 & 0.9951 \\
1-Bounce VJP (No Prior, $\Pi_{\mathrm{mask}}$) & 8.05 & 0.9973 & 39.95 & 0.9956 & 9.37 & 0.9961 & 38.85 & 0.9962 \\
DiffCoSAR L2-Adam (No Prior, $\Pi_{\mathrm{mask}}$) & 6.89 & 0.9979 & 43.67 & 0.9982 & 7.84 & 0.9971 & 41.70 & 0.9981 \\
\midrule
Mag.-Only+TV (Full $\Pi_{\mathrm{ROI}}$, C2) & 12.21 & 0.9966 & 39.05 & 0.9948 & 12.87 & 0.9949 & 37.92 & 0.9953 \\
1-Bounce+TV (Full $\Pi_{\mathrm{ROI}}$, C2) & 4.22 & 0.9992 & 46.64 & 0.9994 & 5.61 & 0.9986 & 44.60 & 0.9993 \\
L2-Adam+TV (Full $\Pi_{\mathrm{ROI}}$, C2) & 3.91 & 0.9992 & 50.24 & 0.9995 & 4.53 & 0.9990 & 47.59 & 0.9995 \\
Student-$t$ Adam+TV (Full $\Pi_{\mathrm{ROI}}$, C2) & 3.63 & 0.9993 & 50.83 & 0.9996 & 3.74 & 0.9993 & 49.28 & 0.9996 \\
\textbf{RS-TGN+TV (Full $\Pi_{\mathrm{ROI}}$, C2)} & \textbf{3.40} & \textbf{0.9994} & \textbf{51.48} & \textbf{0.9997} & \textbf{3.51} & \textbf{0.9994} & \textbf{49.85} & \textbf{0.9997} \\
\bottomrule
\end{tabular*}
\end{table*}

\section{Discussion}\label{sec:disc}
This section examines the physical conditions under which coherent SAR EM inversion succeeds, degrades, or transitions to magnitude-domain adaptation.

\subsection{Material Identifiability and Parameter Coupling}\label{sec:disc_ident}
Local singular value spectra of the real-stacked Jacobian $[\operatorname{Re}J_u;\operatorname{Im}J_u]$ (Fig.~\ref{fig:dir1_scale}(b)) show distinct identifiability regimes. For $D=32$ dielectric half-spaces, conditioning is moderate ($\kappa_{\mathrm{sub}}=22.3$ over $k\le 26$, $\kappa_{\mathrm{all}}=139.3$, $31/32$ modes $>10^{-2}\sigma_1$). In contrast, single-view 5-D magnetic coatings ($K=4,D=20$) suffer severe $\mu_r$--$\varepsilon_r$ collinearity ($\kappa=3009$, $9/20$ modes; single-view inversion achieves $0.76\%$ clean ROI error with $\varepsilon_r'=16.3\%$, $\tan\delta=29.1\%$, $d=14.5\%$, $\mu_r'=34.7\%$, $\mu_r''=69.4\%$, all-20 $32.8\%$). Fisher-greedy 4-acquisition dual-pol broadband3 selection ($\vartheta_{\mathrm{dep}}\in\{15^\circ,35^\circ\}\times\{\mathrm{HH},\mathrm{VV}\}$) lowers $\kappa$ by $5.09\times$ to $591$, indicating that multi-angle polarimetric diversity is needed for magnetic coatings. Similarly, in Table~\ref{tab:coat72}, thin low-loss hull paint ($|\Gamma|\approx 0.97$--$0.996$) approaches the PEC limit where $\tan\delta$ is weakly observable under strong clutter, whereas thick absorbing turret layers ($|\Gamma|\approx 0.49$) recover both $d$ and $\tan\delta$ to $<1\%$.

A related physical nullspace arises under per-view phase elimination (VarPro). On 4-view C2+TV with per-view phase offsets $\phi_v=\sigma_\phi[0,1,-0.75,0.5]$ ($\sigma_\phi\in[0^\circ,180^\circ]$), fixed-phase RS-TGN beats Mag.-Only VJP ($24.40\%$, $\varepsilon_r'=30.02\%$) at $0^\circ$ ($19.73\%$) but degrades to $36.24\%$ at $15^\circ$ ($0.65$\,mm) and $76.71\%$ at $180^\circ$. Unit-modulus phase-only VarPro achieves exact phase invariance ($\max|\Delta\boldsymbol{\theta}|=7.11\times 10^{-15}$) and recovers permittivity to $\varepsilon_r'=7.10\%$ ($4.2\times$ better than Mag.-Only even at $\pm 180^\circ$), while aggregate MRE rises to $52.52\%$ ($\tan\delta=97.94\%$). Physically, for moderate-loss half-spaces ($\varepsilon_r'=5.8,\tan\delta=0.16$), $|\varepsilon_r|=\varepsilon_r'\sqrt{1+\tan^2\delta}=\varepsilon_r'(1+\frac{1}{2}\tan^2\delta+\cdots)$ makes $|\Gamma|$ only second-order sensitive $\mathcal{O}(\tan^2\delta)$, whereas $\angle\Gamma$ is first-order sensitive $\mathcal{O}(\tan\delta)$; freeing $\alpha_v$ places the uniform-hull $\angle\Gamma(\tan\delta)$ into the nullspace unless anchored by a known reference scatterer or ground-bounce phase.

\subsection{Phase, Attitude, and Soil Model Mismatch}\label{sec:disc_geom}
Under physical vertical elevation shifts $\Delta z\in\{1,2,4,8\}$\,mm (Fig.~\ref{fig:taes_conv_att}(b)), phase-only VarPro achieves $27.60\%$, $22.00\%$, $21.34\%$, and $44.11\%$ obs-13 MRE, outperforming Mag.-Only VJP by $10.5$--$13.9$\,pp and fixed-phase RS-TGN by $3.1$--$28.0$\,pp up to $\lambda/4$. However, rigid-body 3-D attitude errors $\Delta\psi\in\{0.1^\circ,0.25^\circ,0.5^\circ,1.0^\circ\}$ (Fig.~\ref{fig:taes_conv_att}(c)) or pitch $\Delta\theta\in\{0.1^\circ,0.25^\circ,0.5^\circ\}$ displace opposite ends of the $7$\,m vehicle by $\ge\pm 6.1$\,mm ($\pm\lambda/5$), inducing spatially varying phase ramps ($\pm 140^\circ$) that a scalar $\alpha_v$ cannot cancel: coherent obs-13 error jumps to $52\%$--$152\%$ ($\varepsilon_r'=38.6\%$--$73.4\%$), whereas Mag.-Only VJP degrades more gracefully ($37.9\%$--$77.2\%$, $\varepsilon_r'=25.9\%$--$36.0\%$ up to $0.5^\circ$).

To address small-angle attitude mismatch directly on the nominal unrotated GPU tape $\mathcal{T}$ without iterative re-raytracing, we exploit the exact first-order rigid-body optical-path derivative $\partial L_{i,v}/\partial\boldsymbol{\omega}$ about vehicle centroid $\mathbf{c}$: $\delta L_{i,v}=-2\hat{\mathbf{k}}_{\mathrm{out},i}\!\cdot\!(\Delta\boldsymbol{\omega}\times(\mathbf{q}_{i,v}-\mathbf{c}))$ on 1-bounce paths, $\delta L_{i,v}=\hat{\mathbf{k}}_{\mathrm{in},1}\!\cdot\!(\Delta\boldsymbol{\omega}\times(\mathbf{c}_{i,1}-\mathbf{c}))-\hat{\mathbf{k}}_{\mathrm{out},i}\!\cdot\!(\Delta\boldsymbol{\omega}\times(\mathbf{q}_{i,v}-\mathbf{c}))$ on rigid vehicle$\to$vehicle 2-bounce paths (preserving the exact two-point lever arm between first-bounce centroid $\mathbf{c}_{i,1}$ and terminal vertex $\mathbf{q}_{i,v}$), $\delta L_{i,v}=(\hat{\mathbf{k}}_{\mathrm{in},i}-\hat{\mathbf{k}}_{\mathrm{out},i})\!\cdot\!(\Delta\boldsymbol{\omega}\times(\mathbf{q}_{i,v}-\mathbf{c}))$ on ground$\to$vehicle paths (Fermat stationarity on $z=0$), and $\delta L_{i,v}=(\hat{\mathbf{k}}_{\mathrm{in},1}-\hat{\mathbf{k}}_{\mathrm{in},i})\!\cdot\!(\Delta\boldsymbol{\omega}\times(\mathbf{c}_{i,1}-\mathbf{c}))$ on vehicle$\to$ground paths. Shifting $\mathbf{L}_i$ directly in GPU memory ($0.25$\,ms/update) inside a 2-iteration coarse-to-fine Student-$t$ pose alignment + OptiX tape-refresh loop on fresh rotated observations locks onto all four yaw errors $\{0.10^\circ,0.25^\circ,0.50^\circ,1.00^\circ\}$ with residuals of just $0.0105^\circ$ (Iter~1; $0.0123^\circ$ Iter~2, where stopping at Iter~1 is triggered once the pose update reaches the native $-1.26$\,dB clutter floor), $0.0095^\circ$, $0.0080^\circ$, and $0.0083^\circ$ (up to $120\times$ pose-error reduction from $1.00^\circ$). Across the full $0.10^\circ$--$1.00^\circ$ sweep (Fig.~\ref{fig:taes_conv_att}(c)), 2-iteration Pose-EM stabilizes obs-13 MRE to $42.84\%$ (Iter~1; $55.03\%$ Iter~2), $47.28\%$, $49.87\%$, and $51.13\%$ ($\varepsilon_r'=24.4\%$--$32.0\%$), beating Fixed-Phase ($76\%$--$132\%$), Phase-VarPro ($52\%$--$132\%$), and Mag.-Only ($69\%$--$135\%$ at $\Delta\psi\ge 0.50^\circ$). Finally, Table~\ref{tab:soil} shows that soil-moisture mismatch ($m_v\in[0.03,0.20]$, true $0.06$) raises target $\varepsilon_r'$ error only mildly ($5.95\%\to 8.18\%$), and unfreezing the ground row from $m_v=0.20$ jointly recovers $\varepsilon_{\mathrm{soil}}'=3.94$ ($3.9\%$ error) and restores $\varepsilon_r'=5.78\%$.

\begin{table}[!t]
\centering
\caption{Soil-Moisture Mismatch and Joint Soil--Target Inversion (Single-View T-72, True $m_v=0.06$, $\varepsilon_{\mathrm{soil}}'=4.10$)}
\label{tab:soil}
\scriptsize
\setlength{\tabcolsep}{1.8pt}
\begin{tabular*}{\columnwidth}{@{\extracolsep{\fill}}lcccc@{}}
\toprule
Soil Setting & $\varepsilon_{\mathrm{soil}}'$ & Obs-13 & $\varepsilon_r'$ & $\tan\delta$ \\
\midrule
Fixed $m_v=0.03$ & 3.44 & 17.77\% & 6.05\% & 29.49\% \\
Fixed $m_v=0.06$ (Exact) & 4.10 & 15.81\% & 5.95\% & 25.66\% \\
Fixed $m_v=0.12$ & 6.12 & 13.93\% & 7.22\% & 20.64\% \\
Fixed $m_v=0.20$ & 10.12 & 13.97\% & 8.18\% & 19.76\% \\
\midrule
\textbf{Joint (init $m_v=0.20$)} & \textbf{3.94} ($3.9\%$) & 17.13\% & \textbf{5.78\%} & 28.49\% \\
\bottomrule
\end{tabular*}
\end{table}

\subsection{Validation With Measured SAR Imagery and Limitations}\label{sec:disc_sample}
\begin{figure}[!t]
\centering
\includegraphics[width=\columnwidth]{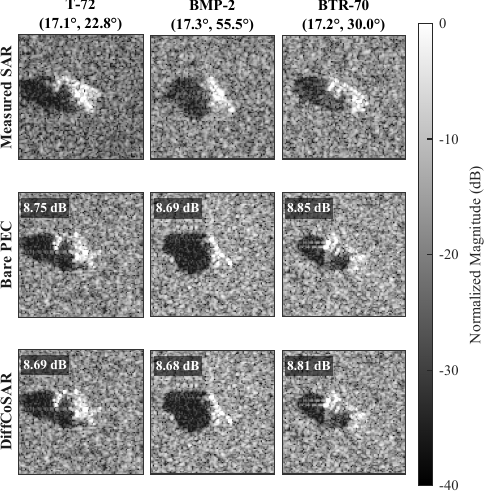}
\caption{Visual comparison on median-error blind AFRL SAMPLE measured chips (8th of 15 withheld scenes per vehicle, unshifted `Reg OFF') for T-72, BMP-2, and BTR-70 under an identical $40$\,dB normalized magnitude scale (top headers: elevation and azimuth). Rows show measured SAR, uncalibrated bare PEC simulation, and DiffCoSAR calibrated output under identical unshifted alignment (badges: gain-invariant ROI RMSE in dB), illustrating that residual discrepancy is dominated by CAD/clutter mismatch and sub-pixel alignment on metallic hulls.}
\label{fig:sample_viz}
\end{figure}

To assess behavior on real radar imagery, we partition each vehicle into CAD material groups ($K=4$ on T-72: steel hull/turret/barrel plus rubber skirts/tracks; $K=3$ on all-steel BMP-2; $K=3$ on BTR-70: steel hull/turret plus rubber tires), calibrate per-part thin coatings $(d,\tan\delta)\in[0.1,3.5]$\,mm$\times[0.05,0.90]$ ($\varepsilon_r'=3.8$ rubber, $6.0$ steel) and two shared sub-pixel shifts $\boldsymbol{\xi}$ via $\mathcal{L}_{\mathrm{log\text{-}mag}}$ on 4 disjoint calibration azimuths per vehicle, and evaluate on 45 withheld measured AFRL SAMPLE chips~\cite{lewis2019sample} (15 unseen azimuths per vehicle at $15.7^\circ$--$17.4^\circ$ elevation, predominantly painted steel $|\Gamma|\approx 0.95$--$1.0$, unphased, $\approx 8.5$\,dB CAD/clutter discrepancy). Converged estimates remain physically plausible ($d\in[0.10,1.63]$\,mm, $\tan\delta\in[0.05,0.13]$), and the learned shared shifts $\boldsymbol{\xi}=(-0.59,-0.17)$, $(-0.26,-0.32)$, and $(-0.59,+0.51)$\,px capture systematic CAD-origin/phase-center offsets in the sensor-aligned chip frame, transferring cleanly across the 15 unseen azimuths (whereas per-chip 2-D FFT captures azimuth-dependent residuals). Fig.~\ref{fig:sample_viz} compares the median-error blind test chip for each vehicle under an identical $40$\,dB grayscale dynamic range. Unshifted (`Reg OFF'), DiffCoSAR ($8.705$\,dB blind ROI RMSE) outperforms bare PEC ($8.753$\,dB, $-0.0479$\,dB, $p=2.87\times 10^{-8}$, $39/45$ wins), 0-step initialization ($8.722$\,dB, $p=2.35\times 10^{-3}$), and 25-eval SPSA ($8.722$\,dB, $p=1.12\times 10^{-3}$). With frozen shifts (`Reg ON`), DiffCoSAR reaches $8.443$\,dB ($-0.3099$\,dB vs.\ PEC Raw, $45/45$ wins), while EM-free 2-D FFT cross-correlation on bare PEC already achieves $8.457$\,dB ($45/45$ wins; post-registration thin-layer gain $-0.035$ to $-0.045$\,dB over bare metal, $p<7\times 10^{-6}$, non-significant over 0-step, $p=0.749$). Together with the $<0.01^\circ$ X-band pose boundary in Section~\ref{sec:disc_geom}, this explains why existing public complex vehicle datasets (e.g., MSTAR, lacking sub-mm CAD and $<0.1^\circ$ pose truth) cannot directly validate coherent EM inversion without joint pose--geometry estimation.

\textbf{Summary of Limitations}: (1)~Fixed-topology tapes omit occlusion-boundary integrals needed for 3-D shape optimization, differentiable PTD edge diffraction, and $b\ge 3$ bounces; (2)~single-band X-band $6\%$ bandwidth leaves trailing $\mu_r$--$\varepsilon_r$ modes weakly observable; (3)~under our tested X-band $7$\,m target configuration, coherent inversion requires $<0.01^\circ$ pose accuracy unless paired with iterative tape-refreshed pose refinement; and (4)~real-data validation here is limited to unphased SAMPLE magnitude adaptation, leaving phase-calibrated chamber/field campaigns as future work.

\FloatBarrier
\section{Conclusion}\label{sec:conc}
This paper presented \textit{DiffCoSAR}, a self-contained multi-bounce wideband coherent SAR forward, discrete-adjoint, and material-JVP framework paired with matrix-free RS-TGN. Combining shared-GL16 quadrature moments, 3-frequency quadratic broadband dispersion, fused GPU VJP, resident fast-trig BP, and adaptive Student-$t$ M-estimation with Charbonnier graph-TV, DiffCoSAR reaches double-precision adjoint consistency ($\le 4.14\times 10^{-15}$), a $6.28\times$ runtime speedup, and accurate material recovery against independent 2-D MoM and 3-D Aden--Kerker Mie full-wave references ($1.22\%$ sphere thickness error) as well as 72-subband coated vehicle benchmarks ($2.04\%$ global and $0.09\%$ turret absorber thickness error across $N=5$ seeds). Under model mismatch and unknown $K$-clutter ($N=10$ matched-budget trials), the robust likelihood and second-order RS-TGN solver yield lower parameter error, $70\times$ tighter 4-view cross-initialization stability, and $51.48/49.85$\,dB withheld HH/VV PSNR, while our boundary analyses quantify the identifiability, pose-accuracy, and unphased measured-SAR regimes governing coherent EM inversion.

\textbf{Data and Code Availability}: Source code will not be released; anonymized synthetic benchmark scenes and evaluation datasets can be made available upon reasonable request.

\bibliographystyle{IEEEtran}
\bibliography{references}

\end{document}